\documentclass{aa}

\usepackage[normalem]{ulem}
\usepackage[dvipsnames]{xcolor}
\usepackage{xspace}
\usepackage{amsmath}
\usepackage{rotating}
\usepackage{threeparttable}
\usepackage{enumerate}
\usepackage{color}
\usepackage[table]{xcolor}
\usepackage{graphicx}
\usepackage{soul}
\usepackage{txfonts}
\usepackage{hyperref}
\usepackage{stfloats}
\usepackage{orcidlink}
\usepackage{lscape}
\usepackage{placeins}

\usepackage{enumitem}

\newcommand{\hstfull}{\textit{Hubble Space Telescope}\xspace}
\newcommand{\hst}{\textit{HST}\xspace}
\newcommand{\jwst}{\textit{JWST}\xspace}
\newcommand{\gaia}{\textit{Gaia}\xspace}
\newcommand{\spitzer}{\textit{Spitzer}\xspace}
\newcommand{\qfit}{\texttt{QFIT}\xspace}

\newcommand{\maspixel}{mas pixel$^{-1}$\xspace}
\newcommand{\masyr}{mas yr$^{-1}$\xspace}
\newcommand{\kms}{km s$^{-1}$\xspace}

\defcitealias{2026A&A...706A.112L}{Paper~I}
\newcommand{\aresI}{\citetalias{2026A&A...706A.112L}}

\definecolor{lightblue}{rgb}{0.90, 0.95, 1.0}

\begin{document}

\title{Astrometric Reconnaissance of Exoplanetary Systems (ARES)}
\subtitle{II. Multi-observatory astrometry and characterization of WISE~J085510.83$-$071442.5}

\titlerunning{ARES II. W0855--07}
\authorrunning{Libralato et al.}

\author{M.~Libralato\thanks{\email{mattia.libralato@inaf.it}}\inst{\ref{aff1}}\orcidlink{0000-0001-9673-7397}
    \and
    L.~R.~Bedin\inst{\ref{aff1}}\orcidlink{0000-0003-4080-6466}
    \and
    C.~Fontanive\inst{\ref{aff2},\ref{aff3}}\orcidlink{0000-0002-2428-9932}
    \and
    A.~J.~Burgasser\inst{\ref{aff4}}\orcidlink{0000-0002-6523-9536}
    \and
    D.~Apai\inst{\ref{aff5},\ref{aff6},\ref{aff7}}\orcidlink{0000-0003-3714-5855}
    \and
    L.~Borsato\inst{\ref{aff1}}\orcidlink{0000-0003-0066-9268}
}

\institute{
    INAF - Osservatorio Astronomico di Padova, Vicolo dell'Osservatorio 5, Padova, 35122, Italy\label{aff1}
    \and
    Institute for Astronomy, School of Physics and Astronomy, University of Edinburgh, Blackford Hill, Edinburgh EH9 3HJ, United Kingdom\label{aff2}
    \and
    Trottier Institute for Research on Exoplanets, Department of Physics, Universit\'e de Montr\'eal, Montr\'eal H3C 3J7, Qu\'ebec, Canada\label{aff3}
    \and
    Department of Astronomy \& Astrophysics, University of California, San Diego, La Jolla, CA 92093, USA\label{aff4}
    \and
    Steward Observatory, University of Arizona, 933 North Cherry Avenue, Tucson, AZ 85721, USA\label{aff5}
    \and
    Lunar and Planetary Laboratory, University of Arizona, 1629 East University Boulevard, Tucson, AZ 85721, USA\label{aff6}
    \and
    Alien Earths Team, NASA ICAR/NExSS, USA\label{aff7}
}

\date{Received 02 November 2026 / Accepted 11 December 2026}

\abstract{
We present the second paper of the Astrometric Reconnaissance of Exoplanetary Systems (ARES) project, focusing on the nearest known Y dwarf, WISE~J085510.83$-$071442.5 (hereafter W0855--07). We combined multi-epoch \hstfull (\hst), \jwst, and \spitzer Space Telescope observations to derive high-precision astrometric parameters. We refined the astrometric parameters with respect to the literature, improving the proper-motion and parallax estimates by factors of 2 and 1.5, respectively. We also estimated the line-of-sight (LOS) radial velocity solely using astrometric arguments. This measurement represents one of the first attempts of a purely astrometric radial-velocity measurement ever obtained for a substellar object. By combining our astrometric estimate with an independent measurement derived from archival \jwst/NIRSpec spectra, we adopted a robust systemic LOS radial velocity of $v_{\mathrm{LOS}} = -46.8 \pm 4.5$ \kms. We ran injection-recovery tests to assess the sensitivity of our astrometric time series in detecting unseen companions orbiting W0855--07. Finally, we performed a full 6D kinematic analysis by comparing the orbital path of W0855--07 in the previous and future 50\,000 yr with that of stars in the \gaia catalog closer than 50 pc, and determine that no encounters closer than 0.5~pc occur in this period.
}

\raggedbottom


\maketitle

\nolinenumbers

\section{Introduction}
\label{sec:intro}

WISE~J085510.83$-$071442.5 (hereafter W0855--07) is the coldest known brown dwarf (spectral type Y) and the fourth-closest system to the Sun. Discovered by \citet{2014ApJ...786L..18L}, W0855--07 is located at a distance of approximately 2.2 pc \citep{2021ApJS..253....7K}, with an estimated effective temperature of $\sim$265--285\,K \citep{2024ApJ...977L..49R,2024AJ....167....5L}, a mass in the range of 3--10\,$M_{\rm Jup}$, and it represents a critical benchmark for substellar and exoplanetary atmospheres, thermal evolution, and formation theories.

Our \hstfull (\hst) General Observer (GO) programs (GO-17080 and GO-17403; PI: Bedin) were originally designed to perform a high-precision astrometric monitoring of W0855--07. The primary scientific driver of these programs was to search for hidden planetary-mass companions by detecting the astrometric wobble induced by their orbital motion around the brown dwarf.  Previous searches for companions around W0855--07 were unsuccessful. Using multi-epoch observations from the \spitzer\ Space Telescope, \citet{2015AJ....150...62M} searched for wide common proper-motion companions to W0855--07 and found none. Similarly, \citet{2016A&A...592A..80Z} found no evidence of resolved companions at tight separations using \hst and VLT observations, concluding that only very accurate astrometry may reveal the presence of close companions to this brown dwarf. At the time, \hst was the only facility capable of delivering the required astrometric precision (down to few hundreds of $\mu$as per epoch) for a target that is extremely faint in the near-infrared and completely invisible in the optical, rendering it inaccessible to \gaia \citep{2016GaiaCit} and ground-based facilities. 

In this second paper of the Astrometric Reconnaissance of Exoplanetary Systems (ARES) project \citep[hereafter Paper~I]{2026A&A...706A.112L} we restrict our focus to the characterization of the main absolute astrometric parameters of W0855--07 (position, parallax, and proper motion). We combine our \hst images with archival \spitzer Space Telescope observations and recently acquired \jwst data. As we will show, the inclusion of \jwst NIRCam data plainly demonstrates that the astrometric capabilities of \hst for such ultra-cool and faint targets have already been dramatically surpassed. Consequently, while the \hst and \spitzer datasets provide a robust baseline and an unprecedented multi-instrument astrometric solution, the direct search for exoplanets around W0855--07 will ultimately rely on the superior sensitivity and resolution of \jwst.

\section{Observations and data reduction}
\label{sec:data}

\begin{figure}
    \sidecaption
    \centering
    \includegraphics[width=\columnwidth]{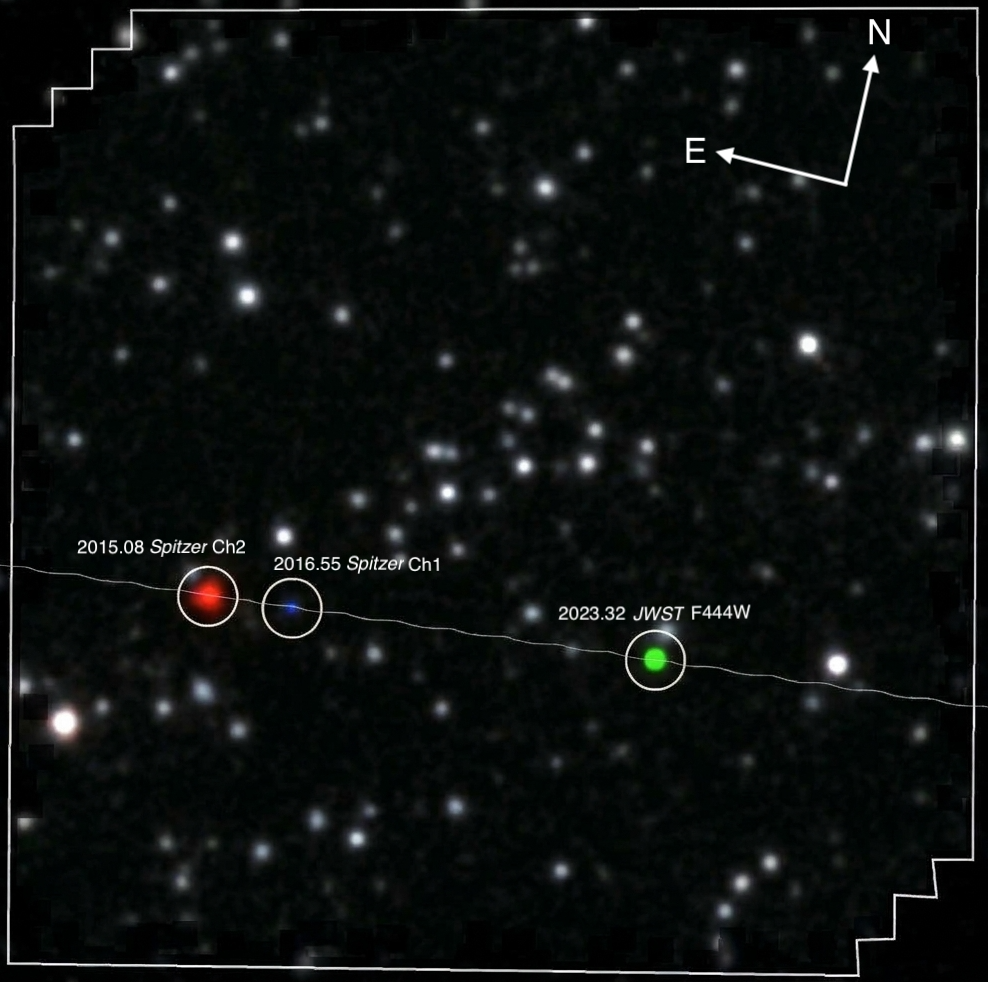}
    \caption{
    Multi-epoch color image of W0855--07. The red, blue, and green channels correspond to the \spitzer Ch2 (epoch 2015.08), \spitzer Ch1 (epoch 2016.55), and \jwst NIRCam F444W (epoch 2023.32; smoothed with a Gaussian filter to match its PSF to that of \spitzer) images, respectively. Due to its high proper motion, W0855--07 appears at three distinct positions along its trajectory, highlighted by white circles. The white line passing through the circles represents the path of W0855--07 predicted by our best-fit astrometric model. The white contour around the field marks the footprint of the \jwst observations.\looseness=-4}
    \label{fig:fov}
\end{figure}

A summary of the datasets examined here is provided in 
Table~\ref{tab:log}\textcolor{magenta}.  In Fig.~\ref{fig:fov}, we show a $\sim 2.5 \times 2.5$ arcmin$^2$ region around the target. Here, we describe the data reduction procedures used to extract the astrometric positions of W0855--07 from the \hst and \jwst images, and summarize the \spitzer measurements retrieved from \citet{2021ApJS..253....7K}.

\begin{table*}[t]
\vspace{0.5cm}
\centering
\caption{Log of the \hst and \jwst observations reduced in this work.}
\begin{tabular}{lllcl}
\hline
\hline
Observing program & PI & Filter & $N_{\rm exp} \times t_{\rm exp}$ & Epoch \\
\hline
\multicolumn{5}{c}{\hst}\\
GO-13802 & Luhman    & F110W & $18 \times 903$\,s & November 2014, March/April 2015 \\
GO-14157 & Luhman    & F105W & $18 \times 903$\,s & March 2016 \\
         &           & F127M & $18 \times 903$\,s & March--April 2016 \\
GO-14233 & Schneider & F105W & $ 8 \times 328$\,s & March 2016 \\
         &           &       & $ 4 \times 303$\,s &            \\
         &           & F125W & $ 4 \times 278$\,s & March 2016 \\
         &           &       & $ 4 \times 303$\,s &            \\
         &           &       & $ 4 \times 328$\,s &            \\
         &           & F160W & $12 \times 303$\,s & March 2016 \\
         &           &       & $68 \times 328$\,s &            \\
GO-17080 & Bedin     & F160W & $18 \times 450$\,s & November 2022, May 2023 \\
         &           &       & $ 2 \times 500$\,s &            \\
GO-17403 & Bedin     & F160W & $18 \times 400$\,s & November 2024, November 2025 \\
\hline
\multicolumn{5}{c}{\jwst}\\
GTO-1230 & Alves de Oliveira & F444W & $6 \times 311.366$\,s & November 2022, April 2023 \\
\hline
\end{tabular}
\tablefoot{The exposure time for the \jwst data is the effective exposure time provided by the header keyword \texttt{EFFEXPTM}.}
\label{tab:log}
\end{table*}

\subsection{\hst data}
\label{subsec:hst_data}

We combined new observations from our programs GO-17080 and GO-17403 with archival data from programs GO-14157 and GO-13802 \citep[PI: Luhman;][]{2016AJ....152...78L}, and GO-14233 \citep[PI: Schneider;][]{2016ApJ...823L..35S}. In total, we analyzed 196 exposures taken over 10 years in five filters.

Unlike the optical observations discussed in \aresI, the \hst data for W0855--07 were primarily collected using the near-infrared channel of the Wide Field Camera 3 (WFC3/IR). Consequently, the data reduction required a tailored approach specifically optimized for this camera. We followed the procedures described in \citet{2018MNRAS.481.5339B}, \citet{2020MNRAS.494.2068B}, and \citet{2021MNRAS.501..911F}.

We started with the calibrated and flat-fielded \texttt{\_flt} images, and extracted the positions and fluxes of all detected sources using the publicly available software \texttt{hst1pass} \citep{2022acs..rept....2A}. We adopted a library of effective point-spread functions (ePSFs) and the geometric-distortion (GD) solutions derived for the WFC3/IR detector by \citet{2016AndersonWFC3IRPSF}. The ePSF is the convolution between the instrumental point-spread function (PSF) due to the telescope optics and the pixel response, i.e., what one actually measures from an image. \texttt{hst1pass} provides a ``quality of PSF fit'' parameter, {\qfit}, defined as the sum of the absolute values of the residuals between the observed pixel values and the ePSF prediction, normalized by the total flux of the source. A \qfit close to 0 is a proxy of a well-measured source; poorly-measured and/or faint objects have large \qfit values. The main limitation of the \hst data set is the signal-to-noise ratio of W0855--07. Being the coldest known brown dwarf, this source is relatively bright at $\lambda > 4$ $\mu$m \citep[e.g.,][]{2024AJ....167....5L}, but is barely visible in the WFC3/IR images. The \qfit of W0855--07 in many images is thus large (i.e., the ePSF-fit quality is low). 

Our PSF-fitting tool detected a local maximum at the expected position of the target in each image. We visually inspected the images and excluded all cases where this local maximum was not clear or was in proximity to bad pixels. These cases were also marked by a negative \qfit{} value. Given that, by definition, the numerator in the \qfit{} expression is always positive, a negative \qfit{} results from a negative flux, which is not physical. As such, excluding these cases (57 out of 196) was straightforward.

\subsection{\jwst data}
\label{subsec:jwst_data}

{\jwst} NIRCam observations were drawn from the Guaranteed Time Observation (GTO) program GTO-1230 (PI: Alves de Oliveira; \citealt{2024AJ....167....5L}). These images were reduced and analyzed following state-of-the-art prescriptions for \jwst astrometry as described in \citet{2022NardielloNIRCam} and \citet{2023NardiellojwstIII}. Similar to the \hst data, positions and fluxes were extracted via ePSF fitting, and positions were corrected for GD as in \citet{2023AN....34430006G}.

We focused on six F444W-filter exposures taken with the long-wavelength NIRCam channel containing the target. As W0855--07 is very bright and well measured in these images, they provide an important anchor for the astrometric fit. However, the target is also near saturation, where brighter-fatter and residual non-linearity effects degrade the quality of the ePSF fit \citep{2023LibralatoNIRISS,2024LibralatoMIRI,2024PASP..136a4503G}. Dedicated follow-up observations with \jwst/NIRCam using a tailored read-out configuration and optimally-designed for astrometric imaging, would improve the astrometric precision for W0855--07 down to the expected $\sim$200\,$\mu$as \citep{2023AN....34430006G}.

\subsection{\spitzer data}
\label{subsec:spitzer_data}

The \spitzer astrometric data used in our analysis were taken from \citet{2021ApJS..253....7K}, which were used to estimate the trigonometric parallaxes for 361 L, T, and Y dwarfs, including W0855--07. The data were acquired in \spitzer programs GO-10168 \citep[PI: Luhman;][]{2014ApJ...796....6L}, GO-90095 \citep[PI: Luhman;][]{2014ApJ...786L..18L}, and GO-13012 \citep[PI: Kirkpatrick;][]{2019ApJS..240...19K,2021ApJS..253....7K} between June 2013 and August 2018. We refer readers to the last set of studies for detailed description of the data reduction procedures and astrometric alignment onto the International Celestial Reference System (ICRS) using the \gaia DR2 catalog \citep{2018A&A...616A...1G}.

\begin{figure*}
    \sidecaption
    \centering
    \includegraphics[width=12.9cm]{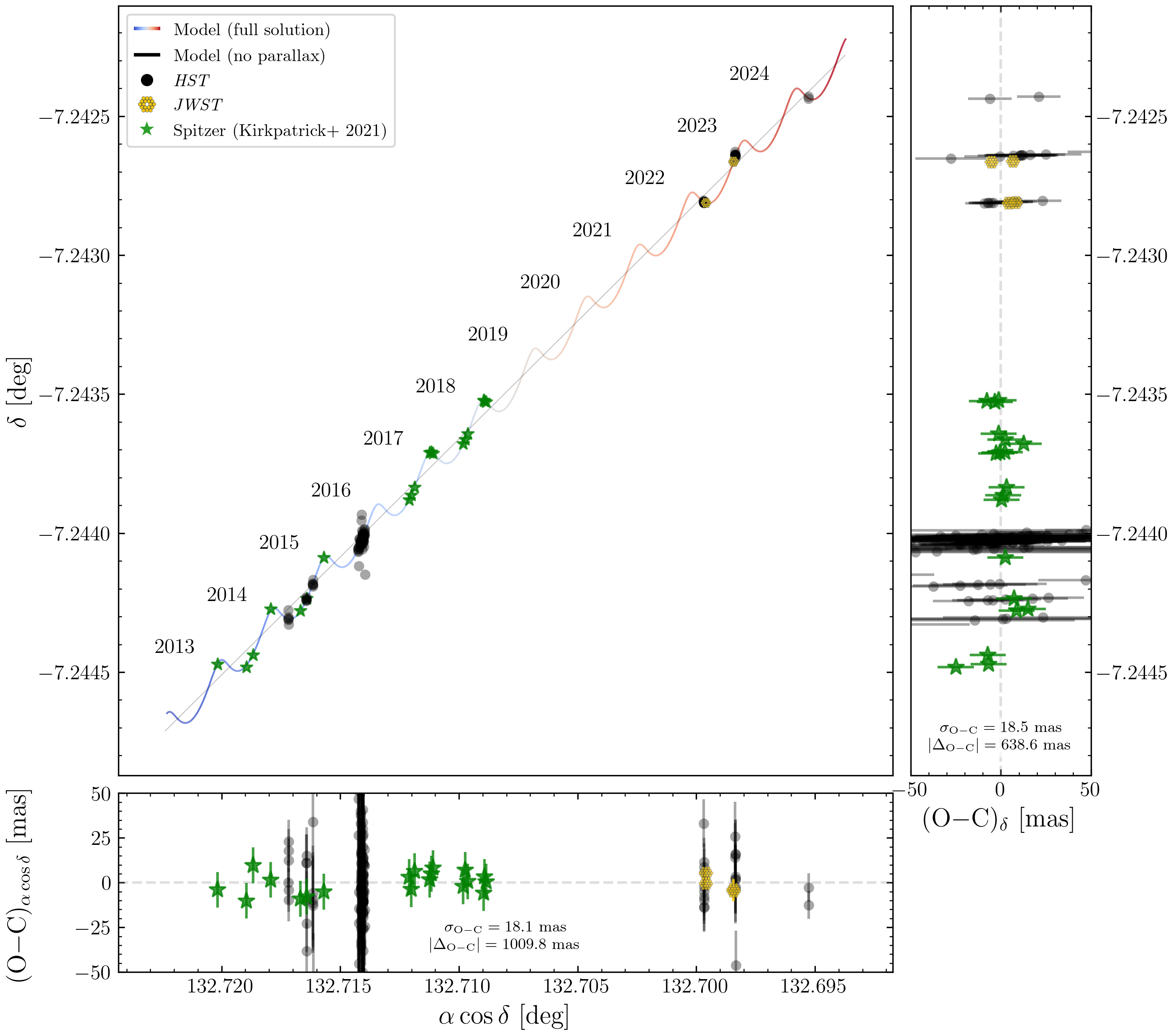}
    \caption{Astrometric monitoring of W0855--07 in the $(\alpha \cos\delta, \delta)$ sky plane. The main panel displays the observed trajectory from \hst (semi-transparent black dots to highlight overlapping epochs), \jwst (gold mirror-shaped markers), and \spitzer \citep[green stars;][]{2021ApJS..253....7K}. The solid gray line traces the expected linear motion (excluding annual parallax), while the colored line represents the full astrometric solution (without the $v_{\text{LOS}}$ fitted), color-coded chronologically from blue to red with increasing epoch. The side panels show the $(\text{O}-\text{C})$ fit residuals in $\alpha \cos\delta$ and $\delta$ relative to zero (dashed gray line), annotated with their standard deviation ($\sigma_{\text{O}-\text{C}}$) and maximum scatter ($\Delta_{\text{O}-\text{C}}$). For visual clarity in the sky path and inset, observed coordinates are projected onto an Earth-geocentric frame; while, $(\text{O}-\text{C})$ residuals are evaluated directly against each spacecraft's native model incorporating topocentric parallax. \looseness=-4}
    \label{fig:astro_fit}
\end{figure*}

\section{Determination of the astrometric parameters}
\label{sec:astrometry}

We followed a procedure similar to \aresI, tailored for our unique dataset of W0855--07. We compared observations and models in the image plane instead of the sky plane, in preparation for the analysis of trailed images in future works. For the \spitzer observations, individual single-image pixel-level catalogs were unavailable, so we relied directly on the equatorial coordinates determined in \citet{2021ApJS..253....7K}. To integrate these archival positions into our astrometric modeling while retaining the advantage of \spitzer's extended temporal baseline, we modified the fitting procedure described in \aresI{} to include a dedicated term that minimizes the Equatorial-coordinate residuals specifically for the \spitzer epochs, as described below.

Briefly, we used the \gaia DR3 catalog \citep{2023A&A...674A...1G} to establish a common, absolute reference frame for all our observations. We selected well-measured \gaia sources in the field of view and propagated their equatorial coordinates to the epoch of each individual \hst and \jwst observation. The epoch propagation accounted for proper motion, parallax, and perspective acceleration. In contrast to \aresI, to determine the observatory-specific parallactic factors we computed the projection equations explicitly using the exact coordinates of \hst, \jwst, \spitzer with respect to the Solar System Barycenter obtained from JPL Horizons via \texttt{astropy}. These coordinates were then projected onto a tangent plane centered at $(\alpha,\delta)_{\rm tan} = (133.78196292, -7.24402667)$ deg, an arbitrary point in the field of W0855--07. These projected coordinates were converted in pixel-based coordinates (with the convention North up and East to the left) using an arbitrary pixel scale (120 \maspixel, which is similar to the pixel scale of the WFC3/IR camera). This pixel-based reference frame is essential for transforming equatorial coordinates to and from the pixel grid of any given \hst and \jwst exposure. We emphasize that the specific values chosen to set up the reference frame do not affect the results, provided they are applied consistently throughout the analysis. By using common background stars in the Gaia DR3 catalog, we computed six-parameter linear transformations (two offsets, change of global scale, rotation, and two so-called skew terms that described the change of scale between $x$ and $y$ axes and the change of perpendicularity between $x$ and $y$ axes) to map the instrumental positions (corrected for GD) onto the absolute \gaia-based reference frame.

The \hst data were taken over the course of more than a decade and in five filters. As the GD correction of \citet{2016AndersonWFC3IRPSF} is filter-independent, to achieve the best astrometric precision as possible we refined the GD calibration of WFC3/IR using the \gaia DR3 catalog as a reference (see \aresI). This step was skipped for the \jwst data, as the GD is tailored to the F444W filter.

The positional uncertainties were calculated using a different approach than in \aresI. For each telescope, instrument, and filter combination, we identified all bright, well-measured stars in common across exposures to derive six-parameter linear transformations onto the \gaia-based reference frame. Using these transformations, we projected the position of W0855--07 in each image into the common frame. To evaluate measurement consistency within each epoch, we adopted the standard deviation of these single-image positions as the final positional uncertainty for that subset of data. For the \spitzer data, we used the quoted error of 10 mas for all measurements from \citet{2021ApJS..253....7K}.

The astrometric parameters and corresponding errors were obtained by using the affine-invariant Markov Chain Monte Carlo (MCMC) method \texttt{emcee} \citep{2013PASP..125..306F}. Starting from the solution provided by \citet{2021ApJS..253....7K} and assuming uniform priors (Table~\ref{tab:astrofit}), we initialized 30 walkers and let them evolve for 50\,000 steps, discarding the first 30\% of the steps as burn-in and thinning the chains by a factor of 50 to reduce auto-correlation. The MCMC parameter space was explored by maximizing the log-likelihood defined as: 
\begin{align*}
    \ln \mathcal{L} = 
    & - \frac{1}{2} \sum_{i = 1}^N \Biggl[ \left(\frac{O_{x,i} - M_{x,i}}{\tilde{\sigma}_{x, i}}\right)^2 + \left(\frac{O_{y,i} - M_{y,i}}{\tilde{\sigma}_{y, i}}\right)^2 \\
    & \qquad\qquad + \ln\tilde{\sigma}^2_{x, i} + \ln\tilde{\sigma}^2_{y, i} \Biggr] \\
    & - \frac{1}{2} \sum_{j = 1}^S \Biggl[ \left(\frac{(O_{\alpha^*,j} - \Delta_{\alpha^*}^{\it Spitzer}) - M_{\alpha^*,j}}{\sigma_{\alpha^*, j}}\right)^2 \\
    & \qquad\qquad + \left(\frac{(O_{\delta,j} - \Delta_{\delta}^{\it Spitzer}) - M_{\delta,j}}{\sigma_{\delta, j}}\right)^2 \\
    & \qquad\qquad + \ln\sigma^2_{\alpha^*, j} + \ln\sigma^2_{\delta, j} \Biggr],
\end{align*}
where the pixel-plane uncertainties for \jwst are inflated by the \qfit parameter:
\begin{equation*}
    \tilde{\sigma}_{x,i} = \sigma_{x,i} \, (1 + \texttt{QFIT}_i), \quad \tilde{\sigma}_{y,i} = \sigma_{y,i} \, (1 + \texttt{QFIT}_i).
\end{equation*}
In these expressions, $O_i$ and $M_i$ denote the observed and model-predicted positions, $N$ is the total number of \hst and \jwst pixel-plane measurements, $S$ is the number of archival \spitzer measurements, and $\alpha^* = \alpha \cos\delta$. The parameters $\Delta_{\alpha^*}^{\it Spitzer}$ and $\Delta_{\delta}^{\it Spitzer}$ represent constant boresight position offsets applied exclusively to the \spitzer frame. The nominal observational errors are given by $(\sigma_{x}, \sigma_{y})$ for image-plane data and $(\sigma_{\alpha*}, \sigma_{\delta})$ for \spitzer data. For each parameter, we adopt the median of the marginalized posterior distribution as the best-fit value, with uncertainties derived from the 16th and 84th percentiles.

To evaluate the impact of potential frame-alignment systematics, we performed model fits both with and without the \spitzer offset parameters ($\Delta_{\alpha^*}^{\it Spitzer}, \Delta_{\delta}^{\it Spitzer}$). Incorporating these offsets increased the marginalized posterior uncertainties on the primary astrometric parameters (position and proper motion) due to parameter covariance over the long temporal baseline. However, it led to a noticeable improvement in the fit residuals: a distinct systematic offset in the \spitzer residuals was fully eliminated, and the independent \hst and \jwst pixel-plane residuals became significantly more centered around zero. Because archival \spitzer astrometry comes from the external catalog of \cite{2019ApJS..240...19K}, over which we have no direct control of the absolute alignment, we included the offset model as it empirically resulted in better residuals.

\subsection{The five-parameter astrometric solution}\label{sec:astrometry5p}

We initially assumed $v_{\text{LOS}} = 0$ \kms when determining the five astrometric parameters of W0855--07: the equatorial coordinates $(\alpha_{\rm ref}, \delta_{\rm ref})$ at the reference epoch $t_{\rm ref} = 2019.0$ (midway through the available temporal baseline), the proper motion $(\mu_\alpha \cos\delta, \mu_\delta)$, and the parallax, $\varpi$. We also included the ($\Delta_{\alpha^*}^{\it Spitzer}, \Delta_{\delta}^{\it Spitzer}$) \spitzer offset parameters.

\begin{figure*}
    \sidecaption
    \centering
    \includegraphics[width=6.44cm]{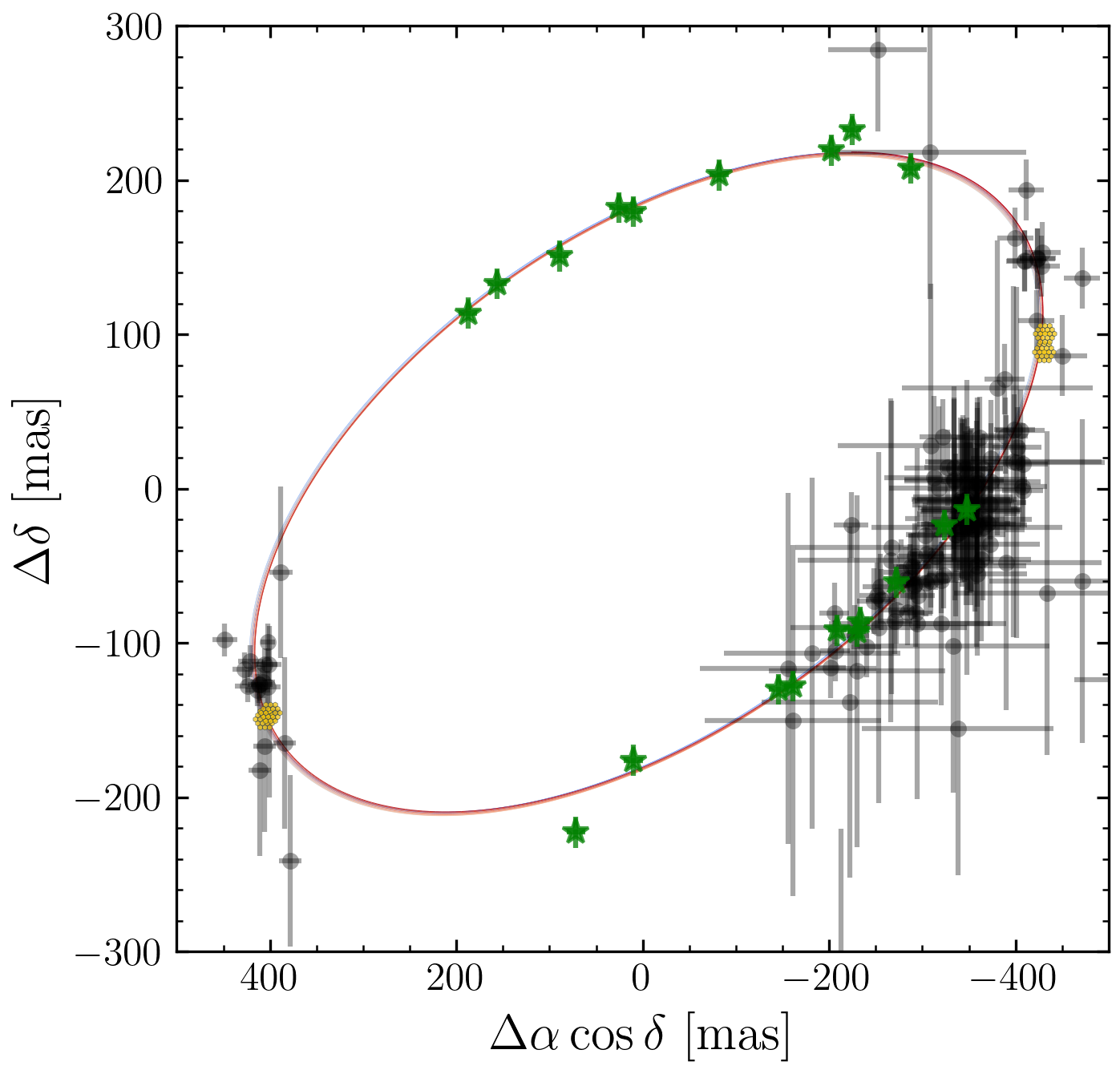}
    \includegraphics[width=6.44cm]{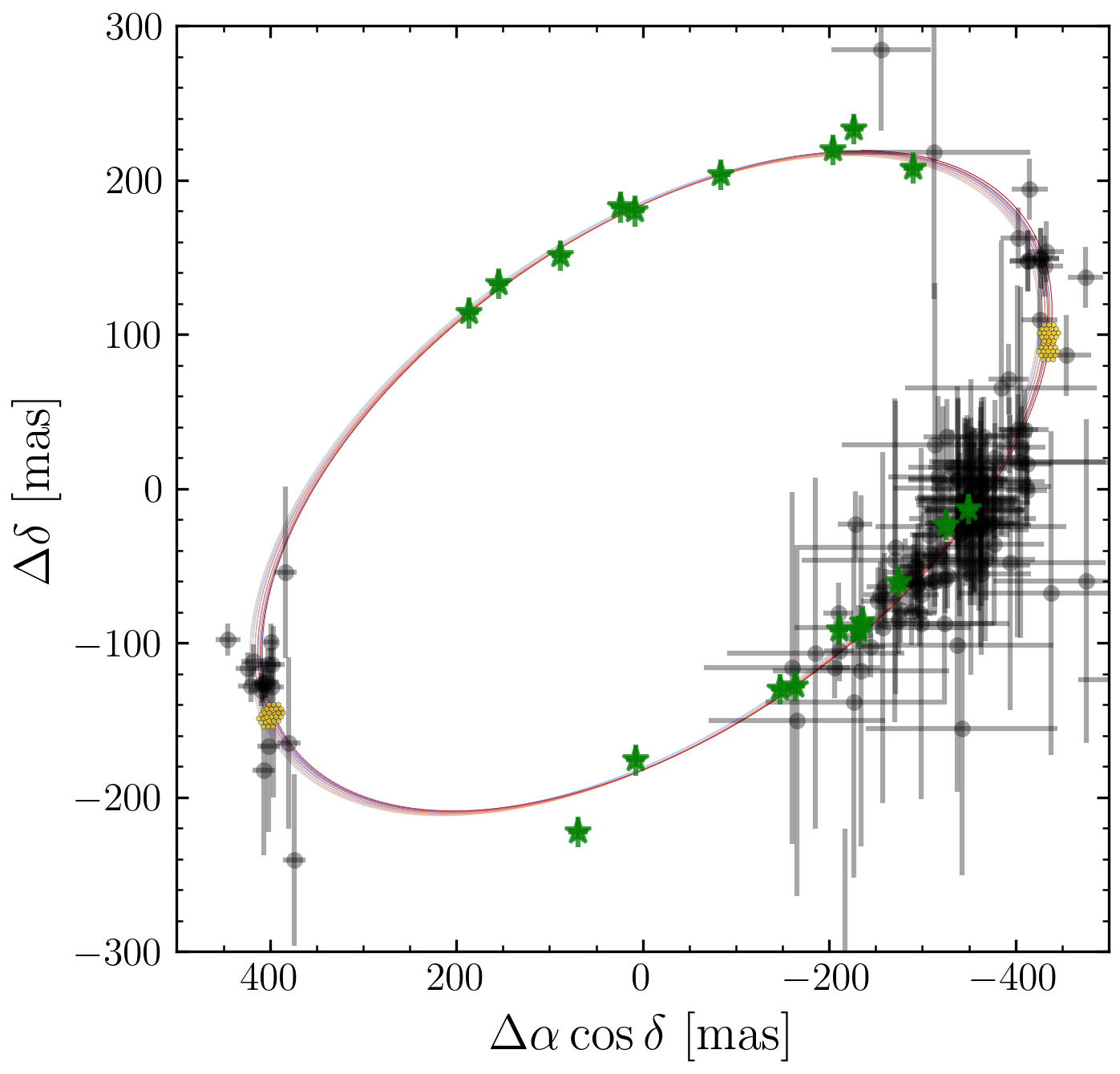}
    \caption{Parallax ellipse projections without (\textit{left}) and with (\textit{right}) $v_{\text{LOS}}$ included in the model fit. The difference between the two models is larger close to the maximum parallax elongation.}
    \label{fig:parallax}
\end{figure*}

We ran the fit excluding all \hst and \jwst images that had less than four stars in common with the \gaia catalog (see Sect.~\ref{sec:astrometry}). We stress that using the positional scatter as a proxy for the error is sensitive to the relative misalignment of individual frames. For example, if one or more images in a given epoch/instrument/filter are systematically offset with respect to the others in the same subset, their positions will show a large scatter and, hence, $(\sigma_{x}, \sigma_{y})$. The \qfit{} parameter provides a proxy for the goodness of the fit, so any issue that alters the shape of the PSF of W0855--07 (or just a low signal-to-noise ratio) in a given image should manifest as a large \qfit{} value. The combination of the positional uncertainty and the \qfit{}-based penalty in the astrometric fit properly weights each measurement. Although the error bars for all filters except \hst{} F160W and \jwst{} F444W can be large (reaching 2.5 pixels, i.e., $\sim$300 mas, in the worst case), these data remain useful. Indeed, as shown in Figs.~\ref{fig:astro_fit} and \ref{fig:parallax}, they allowed us to map specific parts of the parallactic ellipse and provide an independent constraint on the \spitzer{} measurements, which would otherwise dominate the early-epoch fit. While individually these measurements have low precision, collectively they help refine the astrometric parameters. What we are blind to are magnitude- and color-dependent systematics that affect the target and the reference stars differently. Unfortunately, the limited statistics at our disposal do not allow us to gain any insight into these effects. Nevertheless, we described in Appendix~\ref{appendix:fitbest} the result of the fit obtained by considering only a subsample of `best' measurements.

The solution is presented in Table~\ref{tab:astrofit}, and the corner plots are provide in Appendix~\ref{appendix:corner}. Excluding the reference position, which is reported at a different epoch, our values for $\mu_\alpha \cos\delta$, $\mu_\delta$ and $\varpi$ agree with those of \citet{2016A&A...592A..80Z} and \citet{2021ApJS..253....7K} within $\sim$$1\sigma$. Notably, our uncertainties on the proper motion components and parallax are improved by factors of $\sim$2 and 1.5, respectively, with respect to the values from \citet{2021ApJS..253....7K}.

\begin{figure*}
    \sidecaption
    \centering
    \includegraphics[width=6.44cm]{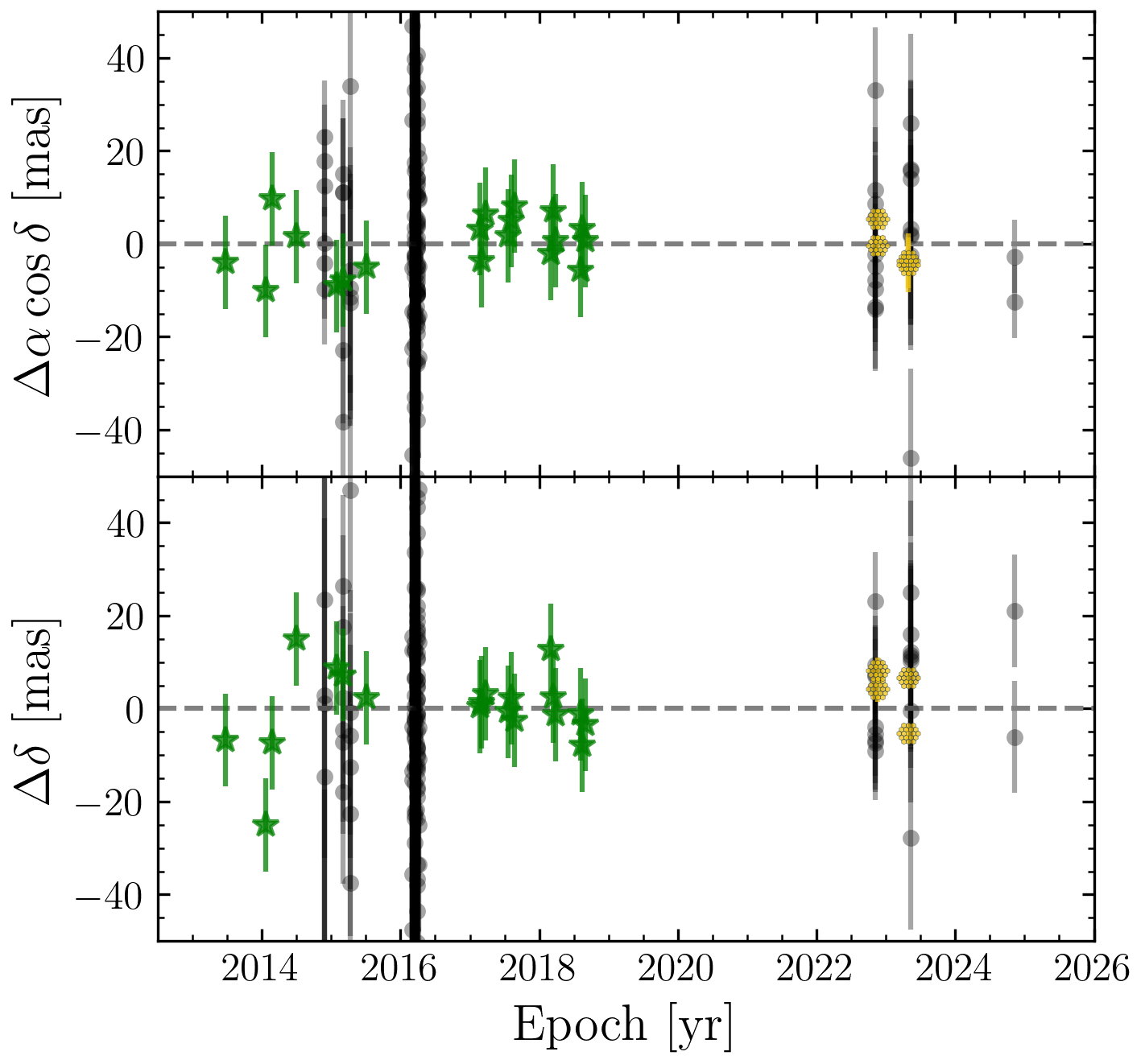}
    \includegraphics[width=6.44cm]{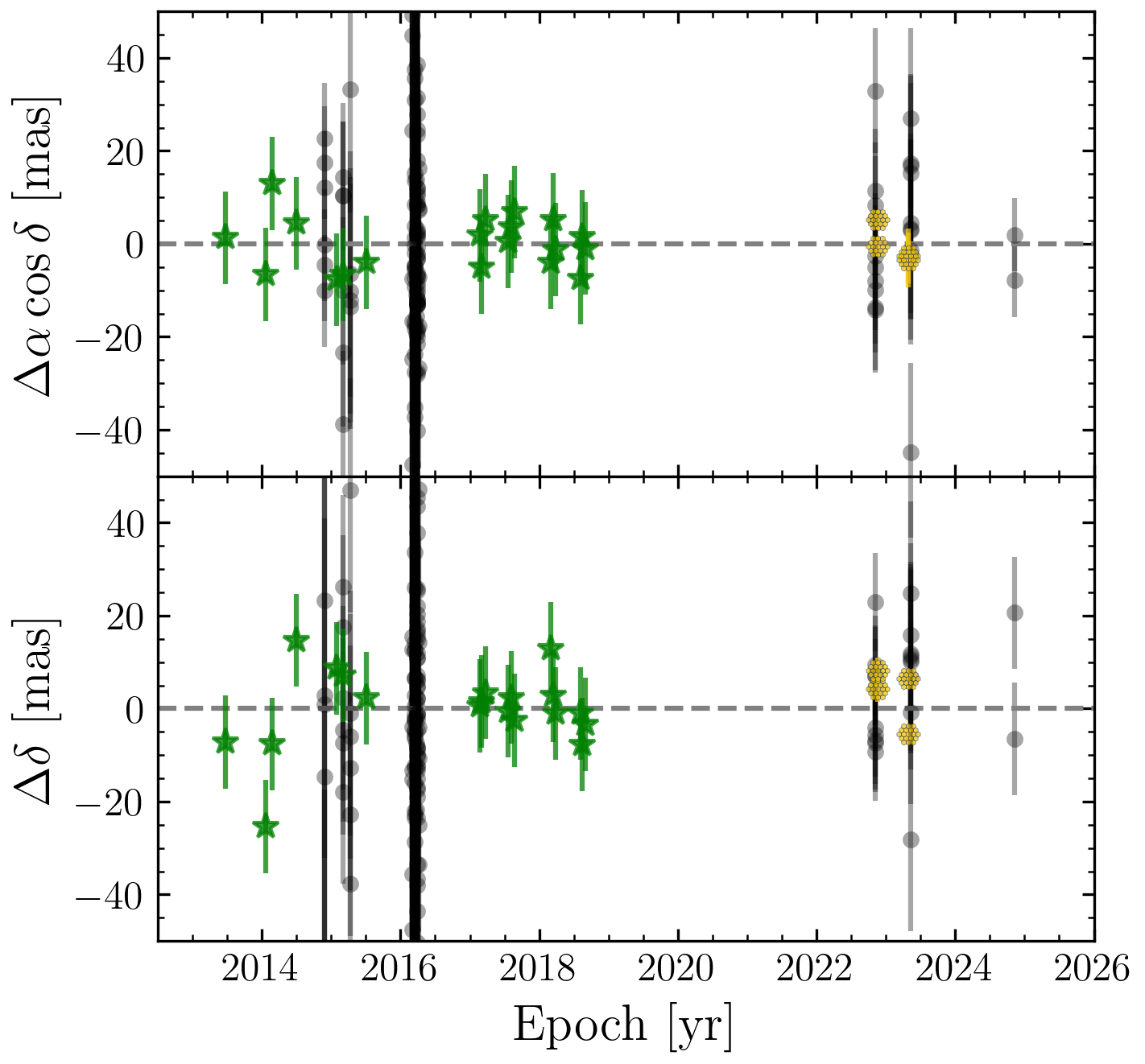}
    \caption{Position residuals along $\alpha\cos\delta$ and $\delta$ as a function of epoch without (\textit{left}) and with (\textit{right}) $v_{\text{LOS}}$ included in the model fit.}
    \label{fig:oc}
\end{figure*}

The resulting astrometric path of W0855--07 across the sky with the best sample is visually presented in Fig.~\ref{fig:astro_fit}. The left panel of Fig.~\ref{fig:parallax} shows the parallax ellipse projection obtained by subtracting the astrometric model of only the linear motion. To allow a direct visual comparison along a unified Earth-geocentric track in all these plots, the positional measurements from \hst, \jwst, and \spitzer were shifted to an Earth-based frame by applying the parallax offset $\Delta_\varpi = \varpi_{@\text{Earth}} - \varpi_{@\text{Spacecraft}}$. All $(\text{O}-\text{C})$ residuals, however, are evaluated strictly in each spacecraft’s original topocentric frame against its corresponding orbital parallax model. The multi-instrument time series allows us to track both the large proper motion of the target and the prominent parallactic loops over a baseline extending from 2013 to 2024. The observed-minus-calculated $(\text{O}-\text{C})$ residuals--plotted as a function of $\alpha\cos\delta$ and $\delta$ in the side panels of Fig.~\ref{fig:astro_fit}, and versus time in the left panel of Fig.~\ref{fig:oc}--show a scatter of $\sigma_{\text{O}-\text{C}} \sim 18$ mas, consistent with the mixed nature of the dataset. The \hst and \jwst positions of W0855--07 used in our analysis are provided in Appendix~\ref{appendix:positions}.

\begin{table*}
\centering
\caption{Priors and astrometric parameters for W0855--07 with the five-parameter and six-parameter solutions.}\label{tab:astrofit}
\begin{tabular}{lrrr}
\hline
\hline
Parameter                                     & Prior                        & Five-parameter-fit value                                      & Six-parameter-fit value \\
\hline
$\alpha_{\rm 2019.0}$ [deg]                   & $\mathcal{U}(133.5, 134.2)$  & $133.775679$ $\left(_{-2.5}^{+2.6}\,{\rm mas}\right)$ & $133.775680$ $\left(_{-4.1}^{+4.1}\,{\rm mas}\right)$ \\
$\delta_{\rm 2019.0}$ [deg]                   & $\mathcal{U}(-7.5,-6.9)$     & $-7.243496$  $\left(_{-2.9}^{+2.9}\,{\rm mas}\right)$ & $-7.243496$  $\left(_{-2.9}^{+2.9}\,{\rm mas}\right)$ \\
$\mu_\alpha \cos\delta$ [mas yr$^{-1}$]       & $\mathcal{U}(-8300,-8000)$   & $-8125.64$   $\left(_{-0.63}^{+0.62}\right)$          & $-8125.72$   $\left(_{-0.64}^{+0.63}\right)$          \\
$\mu_\delta$  [mas yr$^{-1}$]                 & $\mathcal{U}(500,900)$       & $672.88$     $\left(_{-0.67}^{+0.66}\right)$          & $672.88$     $\left(_{-0.68}^{+0.67}\right)$          \\
$\varpi$ [mas]                                & $\mathcal{U}(300,600)$       & $439.9$      $\left(_{-1.5}^{+1.6}\right)$            & $440.1$      $\left(_{-1.6}^{+1.5}\right)$            \\
$\Delta_{\alpha^*}^{\mathit{Spitzer}}$ [mas]  & $\mathcal{U}(-100,100)$      & $12.2$       $\left(_{-4.4}^{+4.4}\right)$            & $10.1$       $\left(_{-4.7}^{+4.7}\right)$            \\
$\Delta_{\delta}^{\mathit{Spitzer}}$ [mas]    & $\mathcal{U}(-100,100)$      & $-0.1$       $\left(_{-5.0}^{+5.0}\right)$            & $-0.1$       $\left(_{-5.0}^{+5.0}\right)$            \\
$v_{\text{LOS}}$ [km s$^{-1}$]                & $\mathcal{U}(-1000,1000)$    & ...                                                   & $-66$        $\left(_{-53}^{+53}\right)$              \\
$\chi^2_{\rm r}$                              & ...                          & 1.02                                                  & 1.02                                                  \\
\hline
\end{tabular}
\tablefoot{The prior and the fitted value of $v_{\text{LOS}}$ applies only to the cases where $v_{\text{LOS}}$ was fitted; for the remaining cases, we assumed $v_{\text{LOS}} = 0$ \kms .\looseness=-4}
\end{table*}

In contrast to \aresI, we neither iterated through the fitting process nor rejected outliers, a choice directly motivated by the nature of our dataset. For \hst, the target was imaged at nearly identical detector positions across all filters except F160W. For \spitzer, we adopted the dataset without modification, as published by \citet{2021ApJS..253....7K}. We tested an outlier/residual correction for the \hst F160W and \jwst F444W data, but it resulted in an artificially low reduced $\chi^2$ ($\chi_r^2 \sim 0.5$) while yielding a scatter similar to that of the uncorrected fit. This justified omitting these steps from the final pipeline.

We computed the Bayesian information criterion (BIC) for fits with and without the \spitzer offset parameters. The BIC is defined as $-2 \ln \mathcal{L} + n_{\rm fit} \ln n_{\rm data}$, where $\mathcal{L}$ is the likelihood described in the text, $n_{\rm fit}$ is the number of fitted parameters and $n_{\rm data}$ is the number of data points used. Although omitting the \spitzer boresight offsets yields a slightly lower $\text{BIC} = 362$ versus $366$, incorporating them significantly improves the empirical residual structure. Specifically, the offset model reduces the overall astrometric root-mean-square (r.m.s.) residuals along $\alpha\cos\delta$ from about 20 mas to 18 mas, eliminates a distinct systematic offset in the \spitzer residuals relative to the best-fit trajectory between 2017 and 2019, and yields tighter, more symmetric pixel-plane residuals for the independent \hst and \jwst data. All fundamental astrometric parameters remain fully consistent within $1\sigma$ between both fits, while $\mu_{\alpha\cos\delta}$ exhibits a minor shift that remains consistent within $2\sigma$. This small adjustment in $\mu_{\alpha\cos\delta}$ is expected, as the archival \spitzer observations span a long temporal baseline and affect the proper motion. Finally, the astrometric parameters obtained without using the \spitzer data are in agreement with all the other estimates at the $1\sigma$ level, but the associated errors are larger.

\subsection{The six-parameter astrometric solution}
\label{sec:astrometry6p}

High-precision astrometry provides a purely geometric, model-independent alternative to determine $v_{\text{LOS}}$. For nearby, high-proper-motion objects, $v_{\text{LOS}}$ can be measured directly through perspective acceleration, i.e., the secular change in proper motion and the apparent change in the size of the annual parallax ellipse as the object moves radially toward or away from the Solar System \citep[e.g.,][]{1999A&A...348.1040D,2000A&A...356.1119L,2002A&A...381..446M}. 

We run our astrometric pipeline to simultaneously fit the five standard astrometric parameters alongside $v_{\text{LOS}}$. The results are provided in Table~\ref{tab:astrofit} ($\text{BIC} = 370$). The full, six-parameter astrometric solution yields a line-of-sight velocity of $v_{\text{LOS}} \sim -66 \pm 53$ \kms. All the other astrometric parameters are consistent with the results from the five-parameter fit. This estimate of $v_{\text{LOS}}$ represents one of the first attempts of a purely astrometric radial velocity measurement for a substellar object. The right panels of Figs.~\ref{fig:parallax} and \ref{fig:oc} present the parallax ellipse and $(\text{O}-\text{C})$ residuals, respectively, for the six-parameter astrometric fit. The scatter $\sigma_{\text{O}-\text{C}}$ is consistent with that in the five-parameter solution, but the inclusion of an additional parameter to fit resulted in slightly larger errors on the astrometric parameters.

\section{Searching for an unseen companion}
\label{sec:search}

We searched the $(\text{O}-\text{C})$ residuals of our five-parameter astrometric solution (lower BIC in our analysis) for the presence of an unseen companion orbiting W0855--07. We first assessed the limits of exoplanet detection imposed by our data through an extensive Monte Carlo injection-recovery test, in which we injected synthetic astrometric signals in our $(\text{O}-\text{C})$ astrometric time series. It is worth noting that this test does not account for the fact that the astrometric fitting procedure described in the previous sections could absorb part of the orbital motion; rather, it is a simple experiment designed to assess our ability to detect a signal in our residuals. We tested $2 \times 10^6$ configurations, divided across two companion mass regimes ($1\,M_{\text{Earth}} \le M \le M_{\text{Jup}}$ and $1\,M_{\text{Jup}} \le M \le 10\,M_{\text{Jup}}$) and periods $0.1\,\text{yr} \le P \le 10\,\text{yr}$, using log-uniform sampling. We sampled the inclination $i$ uniformly in $0 \le \cos i \le 1$. The remaining orbital parameters (eccentricity, argument of periastron, longitude of ascending node, mean anomaly) were sampled uniformly as well. For a given companion mass and orbital period, we computed the semi-major axis of the primary's Keplerian orbit scaled by the mass ratio. The astrometric perturbation along $\alpha^*$ and $\delta$ were computed using the Thiele-Innes constants \citep{1883AN....104..245T,1926CiUO...68..352V}. We neglected the light contribution of the companion. We analyzed each time series independently in $\alpha^*$ and $\delta$  across the \hst, \jwst, and \spitzer data using the Generalized Lomb-Scargle (GLS) periodogram\footnote{\url{https://github.com/mzechmeister/GLS}} \citep{2009A&A...496..577Z}, and considered a trial as `recovered' if the false-alarm probability (FAP) in either $\alpha^*$ and $\delta$ was lower than 0.1\% and the recovered period was within 5\% from the injected one.

\begin{figure}
    \sidecaption
    \centering
    \includegraphics[width=\columnwidth]{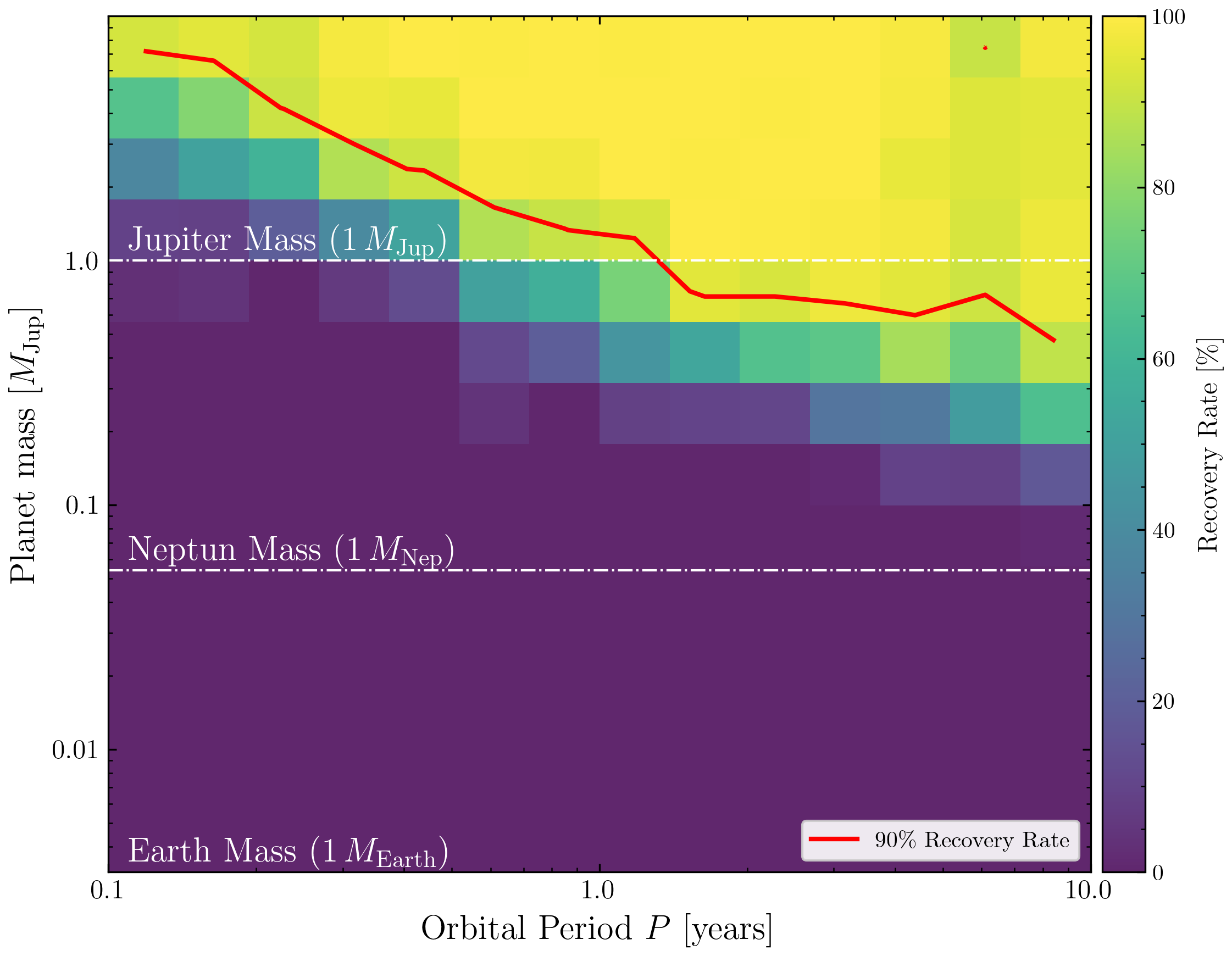}
    \caption{Mass versus period of the injected planet, color-coded by the recovery rate assuming a mass for W0855--07 of 3 $M_{\text{Jup}}$. The data are binned in a logarithmic grid spanning period and planet-mass spaces. The red line indicates the 90\% recovery-rate threshold.}
    \label{fig:search}
\end{figure}

Given the uncertainty in the mass of W0855--07 (3–10 $M_{\text{Jup}}$; \citealt{2024AJ....167....5L}), we ran the test twice, assuming a mass of 3 and 10 $M_{\text{Jup}}$ respectively. Figure~\ref{fig:search} shows a map with mass versus period of the injected planet, color-coded by the recovery rate assuming a mass for W0855--07 of 3 $M_{\text{Jup}}$ \citep{2024AJ....167....5L}. The 90\% completeness limit for the mass of undetected companions is 3.1 $M_{\mathrm{Jup}}$ overall, reaching its highest sensitivity at orbital periods $P > 5$ yr (0.6 $M_{\mathrm{Jup}}$) and dropping to 4.6 $M_{\mathrm{Jup}}$ for short periods ($P \le 1$ yr). Sub-giant planets seem instead out of our data's reach. Our test also shows that we are less sensitive to orbital configurations with high inclination and/or eccentricity. Assuming a mass for W0855--07 of 10 $M_{\text{Jup}}$ we found similar results, but the 90\% threshold shifts to higher masses (6.0 $M_{\mathrm{Jup}}$ overall, and 1.3 $M_{\mathrm{Jup}}$ for $P > 5$ yr), as expected.

Within our dataset, we did not detect any prominent signals, especially for companions of similar mass (analogously to the results of \citealt{2015AJ....150...62M} and \citealt{2016A&A...592A..80Z}). We stress that this non-detection does not necessarily preclude the existence of a companion with a lower mass than our detection thresholds.

An alternative approach to search for companions in astrometric data is the proper motion anomaly (PMa) technique \citep{2019KervellaPMa, 2022KervellaPMa}. Unseen companions perturb the sky-projected motion of its visible primary through gravitational interactions, with the perturbation amplitude depending on the companion's mass and orbital architecture. On short time scales, the observed proper-motion vector reflects both the system's space motion and the instantaneous orbital motion around the system's barycenter. On time scales comparable to or longer than the orbital period, these orbital perturbations average out, yielding the true barycentric proper motion. Comparing long-term (orbit-averaged) and short-term (`instantaneous') proper-motion measurements of W0855--07 can therefore reveal the presence of an unseen companion via its PMa.\looseness=-4

We compared our long-baseline proper motion ($\sim$9 yr baseline) with short-term proper motion computed over a sub-sample of our data set. Specifically, we repeated our astrometric analysis using only astrometry between 2021 and 2024, fixing $\alpha_{2019.0}$, $\delta_{2019.0}$, $\varpi$ and $v_{\text{LOS}}$ (when fitted) to the values obtained over the full dataset.  We estimated the value of the PMa following the approach described in \citet{2019KervellaPMa} and \aresI. We run a Monte Carlo simulation with $10^5$ realizations, drawing all measurement uncertainties from random Gaussian distributions while sampling the mass of W0855--07 uniformly across 3--10 $M_{\mathrm{Jup}}$ \citep{2024AJ....167....5L}. We measure PMa components of:
\begin{equation*}
    (\Delta\mu_{\alpha^*},\Delta\mu_\delta) = (-0.05 \pm 0.70, 0.06 \pm 0.67) \text{ mas yr}^{-1} \, .
\end{equation*}
These values are consistent between our five-parameter and six-parameter fits, and indicate no detectable PMa. Note that we did not account for sample overlap. We propagated the uncertainties of all astrometric parameters, adopting the errors from the complete astrometric fit for the parameters that were not fitted in the computation of the short-term proper motion.

\section{Spectroscopic radial velocity and final adopted kinematics}
\label{sec:spectroscopy}

We analyzed archival \jwst spectral observations taken with the Near-Infrared Spectrograph (NIRSpec; \citealt{2022A&A...661A..80J}) from two independent programs, GTO-1230 (PI: Alves de Oliveira; \citealt{2024AJ....167....5L}) and GO-2327 (PI: Skemer; \citealt{2024ApJ...977L..49R,2026ApJ..1008..131K}), to derive a robust estimate of $v_{\rm LOS}$ for W0855--07. The GTO-1230 data consist of two sets of observations, one with the G395M grating and the F290LP filter, and one with the PRISM disperser and the CLEAR filter.
Because of its insufficient spectral resolution, we excluded the PRISM data, and relied exclusively on the G395M observations. A test run with the PRISM data yielded a broad and unconstrained cross-correlation peak. The GO-2327 data comprise 11 hours of time-series observations (44 integrations) with the G395M grating and F290LP filter.\looseness=-4

We determined $v_{\rm LOS}$ from the NIRSpec/G395M data via the cross-correlation function (CCF) method against synthetic Elf Owl version 2 atmospheric models \citep[$T_{\rm eff}=275$\,K, $\log g=4.0$;][]{2024ApJ...963...73M,2025RNAAS...9..108W}. Prior to the CCF, to mitigate the high-frequency instrumental fringing (`wiggles') inherent to the undersampled NIRSpec data, we adapted the single-pixel modeling approach described in \citet{2025A&A...703A..54D}. We modeled the pseudo-continuum with a second-degree polynomial and fitted the residuals with a sinusoidal function to subtract the dominant Moir\'e pattern. All spectra were subsequently continuum-normalized.

For the GTO-1230 data, we split the spectrum into sequential 0.2-$\mu\text{m}$ chunks, and computed the CCF between observed and template spectra for each chunk. By combining these multiple measurements, we obtained $v_{\rm LOS}^{\text{GO-1230}} = -45.4 \pm 7.9$ \kms (statistical error). For the GO-2327 data, a 2D Gaussian fit to the target acquisition (TA) image (\texttt{NRS\_WATA}) revealed a displacement of the source centroid of $\Delta x = +0.138$ pixel ($+$0.0142 arcsec) from the nominal center of the reference aperture prior to the science exposures. Because the standard \jwst pipeline does not currently apply a source-position wavelength correction for a target misaligned in the slit, this spatial offset translates directly into a wavelength shift. Given the G395M-grating dispersion scale ($\sim 87$ \kms pixel$^{-1}$), this introduces an apparent Doppler bias of $\Delta v_{\text{TA}} \simeq +12$ \kms, which we subtracted from our barycentric velocities after the CCF analysis. We treated each of the 44 integrations of this dataset independently to estimate a robust uncertainty, obtaining a corrected statistical measurement of $v_{\rm LOS}^{\text{GO-2327}} = -47.0 \pm 1.2$ \kms. In addition to the stated statistical errors, we followed recent literature \citep[e.g.,][]{2026ApJ..1011...87H} in accounting for calibration errors in the \jwst wavelength solution. Although the 5 \kms systematic uncertainty floor was originally estimated for the G395H grating, the medium-resolution G395M data are subject to the same (or slightly worse) instrumental systematics. Therefore, we conservatively adopted this 5 \kms systematic floor for both G395M epochs.

These independent spectroscopic measurements are highly consistent with each other ($\Delta v_{\rm LOS} \sim 1.6$ \kms), and in agreement with our purely-astrometric estimate ($v_{\rm LOS} = -66_{-54}^{+53}$ \kms). Combining all three measurements through an inverse-variance weighted mean, we find:
\begin{equation*}
    v_{\rm LOS} = -46.8 \pm 4.5\,\text{km s}^{-1} \, .
\end{equation*}

\begin{figure}[t]
    \centering
    \includegraphics[width=\linewidth]{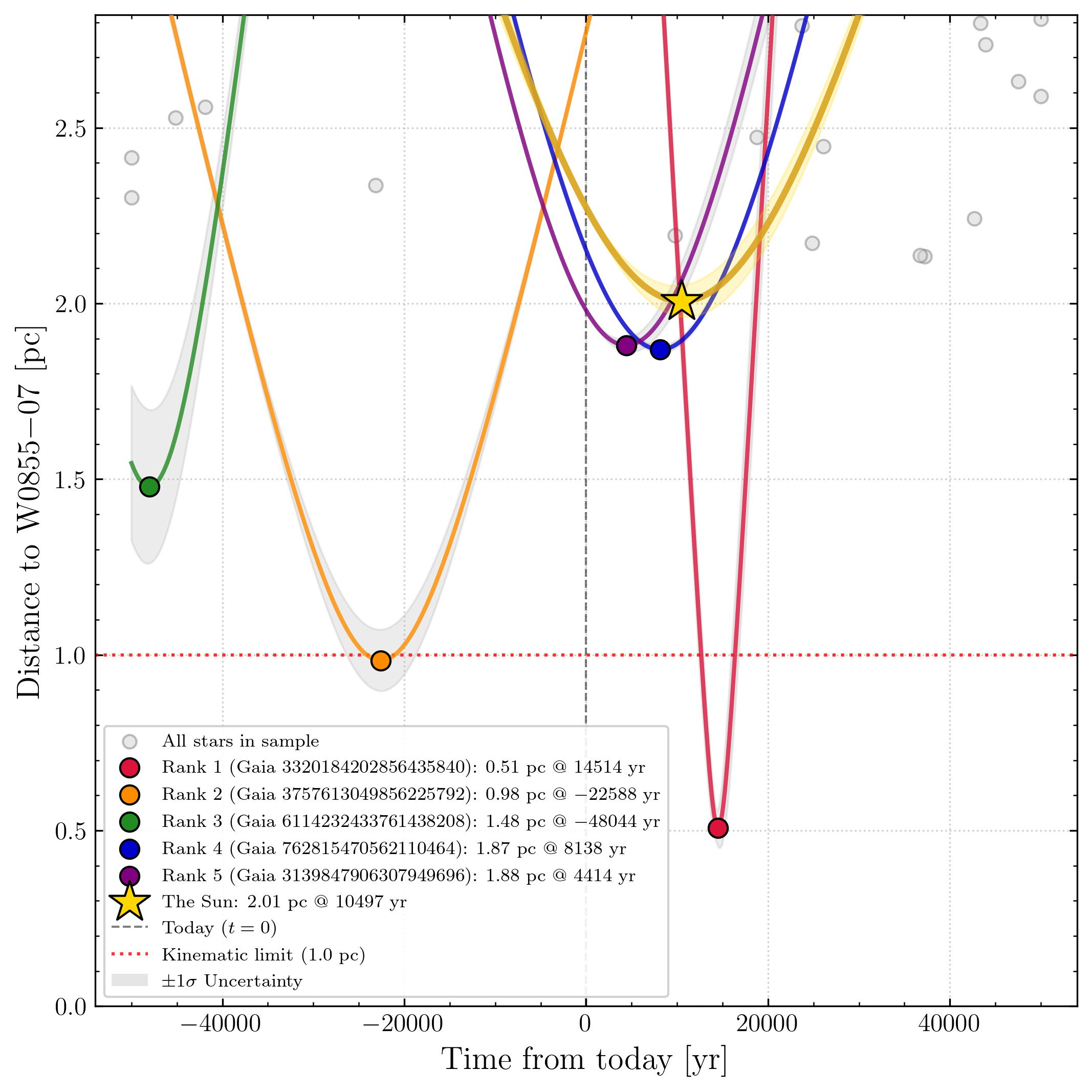}
    \caption{Kinematic integration of the spatial distance between W0855--07 and its closest neighbor stars (including the Sun) over a $\pm 50\,000$-yr window. The solid curves denote the mean distance evolution, while the shaded gray regions represent the $1\sigma$ uncertainties propagated from the 6D phase-space errors of both W0855--07 and the respective \gaia DR3 stars. The red dotted line indicates the $1.0$-pc kinematic threshold. The closest predicted short-term encounter is with the isolated white dwarf G~99-47 (\gaia \texttt{source\_ID} 3320184202856435840) at $\sim$0.51 pc in $\sim$14\,500 yr, but its unreliable large $v_{\rm LOS}$ makes this possible encounter less significant. W0855--07 is also shown to be near its closest historical approach to the Sun (yellow star, $\sim$2.01 pc in $\sim$10\,500 yr).}
    \label{fig:close_encounters}
\end{figure}

\section{Origin, short-term kinematics and close encounters}
\label{sec:kinematics_encounters}

To assess the motion of W0855--07 in our Galaxy, we used the \texttt{AGAMA} code\footnote{\url{https://github.com/GalacticDynamics-Oxford/Agama}} \citep{2019MNRAS.482.1525V}, adopting the Galactic gravitational potential of \citet{2017MNRAS.465...76M}, and integrating over the past 1.5 Gyr. We find the Galactic orbit of W0855--07 is consistent with the thick-disk population, with a moderate eccentricity $e \sim 0.29$, a maximum vertical displacement $|Z|_{\rm max} \sim 2.03$ kpc), and circularity of 0.89. The circularity is defined as the ratio between the vertical angular momentum ($L_z$) and the angular momentum of a circular orbit with the object energy ($L_{z,{\rm circ}}$) defined as in \citet{2019A&A...630L...4M}. Assuming the default \texttt{AGAMA} parameters, with $(U, V, W)_{\odot} = (12.9, 245.6, 7.8) \text{ km s}^{-1}$, and Sun distance from the Galactic Center of 8.122 kpc, and a circular motion at the Sun distance of 234.04 \kms \citep{2023ApJ...946...73Z}, we obtained a value of $(U, V, W)_{\text{heliocentric}} = (-35.70^{+2.42}_{-2.85}, 44.53^{+3.38}_{-3.88}, -81.70^{+1.87}_{-1.73}) \text{ km s}^{-1}$, which yields to $(U, V, W)_{\text{LSR}} = (-22.80^{+2.42}_{-2.85}, 56.09^{+3.38}_{-3.88}, -73.92^{+1.87}_{-1.73}) \text{ km s}^{-1}$.

W0855--07 has an estimated age between 1 and 10 Gyr \citep{2024AJ....167....5L}. Given the current uncertainties in its phase-space parameters (dominated by the residual uncertainty in the systemic $v_{\rm LOS}$), propagating its Galactic orbit its lifetime to trace its exact origin is not dynamically meaningful; the 3D positional uncertainty exceeds 1 pc only beyond an integration window of $\sim \pm 217\,000$ yr. For this reason, we investigated potential past and future close encounters between W0855--07 and neighbor stars within a 50-pc volume using the \gaia DR3 catalog in a $\pm50\,000$-yr window. We selected a subsample of objects based on their renormalized unit weight error (\texttt{RUWE} $<$ 1.4), parallax error ($<1.5$ mas) and signal-to-noise ratio (\texttt{parallax\_over\_error} $>$ 5; \citealt{2022ApJ...935L...9B}), proper-motion errors ($<1.5$ \masyr), and \texttt{astrometric\_params\_solved} $>$ 3. The parallaxes were corrected for the zero-point bias described in \citet{2021gaiaplxbias} using the associated code.\footnote{\url{https://gitlab.com/icc-ub/public/gaiadr3_zeropoint}} Figure~\ref{fig:close_encounters} shows an overview of the results of our test. 

We identified two encounters closer than $\sim$1 pc within a $\pm 50\,000$-year window. The most interesting past experience of W0855--07 is a passage within $\sim$0.98 pc from the M-dwarf LP~731-58 (\gaia \texttt{source\_id} 3757613049856225792) approximately 22\,600 yr ago. Focusing on the short-term future, W0855--07 is currently near its closest approach to the Sun, with a minimum distance of $\sim$2.01 pc expected in roughly 10\,500 years. Shortly after, W0855--07 should experience a significant encounter with the isolated white dwarf G\,99-47 (V1201 Orionis; \gaia \texttt{source\_id} 3320184202856435840), with a minimum distance of $\sim$0.51 pc in approximately 14\,500 yr. However, \citet{2022ApJ...935L...9B} reported a unreliable large $v_{\rm LOS}$ for this source, making this possible encounter less significant. Therefore, we conclude that, using the nominal \gaia-based trajectories, no significant close encounter is expected for W0855--07.

\section{Photometric variability of W0855--07}
\label{sec:LC}

The multi-epoch \hst and \jwst measurements examined in this study provide the opportunity to examine long-term photometric variability in this cold brown dwarf. We followed the procedure described in \citet{2026MNRAS.546ag284F}, using the output measurements from the first-pass photometry to combine the individual flux measurements within each filter and epoch. The \qfit parameter was used as a weight (as 1/{\qfit}$^{2}$) to obtain a weighted mean and rms within each dataset that is representative of the quality of each measurement. We found that the only reliable results from the first-pass photometry were in the WFC3/IR F160W and NIRCam F444W bands, where W0855--07 is brighter. In all other \hst filters, the extracted flux is consistent with noise, and more advanced ``multiple-pass'' methods (e.g., \citealt{2017ApJ...844..164B}; \citealt{2018MNRAS.481.3382N}; \citealt{2022LibralatoPMcat}) are needed to reliably recover fluxes at very low SNR. Using the zero-point derived in \citet{2026MNRAS.546ag284F}, we obtained F160W magnitudes spanning 23.74--23.93\,mag across the five epochs acquired between 2016.20 and 2024.85, consistent with the $23.91\pm0.05$\,mag reported in
that study. We found no significant variations in the F160W photometry across these epochs, with the values from each dataset mutually consistent to within $\sim$1$\sigma$. With 8 to 48 individual images available within each dataset, spanning $2.0$ to $13.2$\,h, we also searched for periodic variability within individual epochs, although no statistically significant trend or periodicity was identified.\looseness=-4

At longer wavelengths, W0855--07 has previously been found to be variable, with peak-to-peak amplitudes of a few percent in the 4--5\,$\mu$m range reported by \citet{2016ApJ...832...58E} based on \spitzer data. More recently, \citet{2026arXiv260920664M} and \citet{2026ApJ..1008..131K} have measured significant variability in JWST/NIRSpec spectral monitoring, by up to 10\% in the 4.6~$\mu$m CO band. We calibrated the NIRCam instrumental magnitudes following the prescriptions of \citet{2024A&A...690A.371L}. Briefly, we compared our photometry with that obtained via aperture photometry from the \jwst level-3 (\texttt{\_i2d}) mosaic image. Aperture and sky-annulus radii were taken from the latest aperture-correction reference file of NIRCam in the \jwst Calibration Reference Data System (CRDS). The unit of the \texttt{\_i2d} images is MJy sr$^{-1}$, so we first converted the aperture-corrected surface brightness into magnitudes in the AB system, and then in Vega system using the AB-to-Vega zero-point available in the CRDS. Finally, we cross-identified the same stars in the PSF- and aperture-based catalogs and computed the zero-point, which was added to our instrumental magnitudes to compute calibrated Vega photometry. This process was run independently for each epoch. Uncertainties in the photometric calibration are included in our reported W0855--07 NIRCam magnitudes. Our two NIRCam F444W epochs yielded magnitudes of $14.099 \pm 0.037$ and $14.152 \pm 0.024$\,mag respectively, differing by $0.053 \pm 0.044$\,mag, a $<$2$\sigma$ difference. With only two photometric epochs containing 2 and 4 images respectively, and with the possibility of systematic bias due to W0855--07 being close to saturation, these data are too limited to draw meaningful conclusions on the variability of W0855--07.

\section{Conclusions}
\label{sec:conclusions}

We have analyzed astrometric measurements of the coldest known brown dwarf, W0855--07, by combining \hst, \jwst, and \spitzer data. We derived updated five- and six-parameter astrometric solutions, improving the proper motion and parallax uncertainties relative to literature values by factors of $\sim 2$ and $1.5$, respectively. Exploiting perspective acceleration over our extended baseline, we also obtained a purely geometric line-of-sight radial velocity, one of the first attempts of a purely astrometric $v_{\rm LOS}$ determination for a substellar object. From archival \jwst/NIRSpec spectra, we measured a spectroscopic $v_{\rm LOS}$ = $-46.8 \pm 4.5$ \kms that is consistent with our astrometric determination, but a factor of 10 more precise. 

We searched our astrometric time series for the presence of unseen companions, using Monte Carlo injection-recovery tests to establish upper limits on companion mass and orbital period accessible to our data. While we can rule out Jupiter-mass companions across wide separations, sub-Jupiter giant planets remain beyond our detection limit. 

Using our precise 3D kinematics, we characterized the galactic orbit of W0855--07, finding its motion to be consistent with the thick-disk population. We also investigated past and future stellar encounters within the solar neighborhood, finding that W0855--07 will reach its closest approach to the Sun ($\sim$2.01 pc) $\sim$10\,500 yr in the near future, followed by a possible, yet less likely given the uncertainty in the $v_{\rm LOS}$, close encounter with the white dwarf G\,99-47 ($\sim$0.51~pc).

While \hst and \spitzer observations provide an essential historical baseline to constrain the proper motion of W0855--07, its brightness at 4--5 $\mu\text{m}$ makes \jwst the best facility for ongoing astrometric monitoring of it and other ultra-cool, nearby, substellar targets. Dedicated, multi-epoch \jwst imaging will be key to pushing companion searches around W0855--07 and its counterparts into the low-mass planetary regime.

\begin{acknowledgements}
ML dedicates this paper to the memory of FL, who recently passed away, without whom this journey would not have been possible.
ML acknowledges partial support from the ``IAF: Astrophysics Fellowships in Italy''. ML and LRB acknowledge partial support by the INAF grant ``Improved Astrometric and Photometric Techniques with Space Telescopes'' (Ob.Fu. 1.05.23.05.05 -- CUP: C93C23006710005).
AB and DA acknowledge partial support from \hst{} GO-17080 and 17403.
LB acknowledges support from CHEOPS ASI-INAF agreement n. 2019-29-HH.0.
Based on observations with the NASA/ESA \textit{HST}, obtained at the Space Telescope Science Institute, which is operated by AURA, Inc., under NASA contract NAS 5-26555. This work has made use of data from the European Space Agency (ESA) mission {\it Gaia} (\url{https://www.cosmos.esa.int/gaia}), processed by the {\it Gaia} Data Processing and Analysis Consortium (DPAC, \url{https://www.cosmos.esa.int/web/gaia/dpac/consortium}). Funding for the DPAC has been provided by national institutions, in particular the institutions participating in the {\it Gaia} Multilateral Agreement. This research made use of \texttt{astropy}, a community-developed core \texttt{python} package for Astronomy \citep{astropy:2013, astropy:2018}, \texttt{emcee} \citep{2013PASP..125..306F}, \texttt{pygtc} \citep{Bocquet2016}. This work also employed \texttt{PyGaia}, which is based on the effort by Jos de Bruijne to create and maintain the \gaia Science Performance pages (with support from David Katz, Paola Sartoretti, Francesca De Angeli, Dafydd Evans, Marco Riello, and Josep Manel Carrasco), and benefits from the suggestions and contributions by Morgan Fouesneau, Tom Callingham, John Helly, Javier Olivares, Henry Leung, Johannes Sahlmann.
\end{acknowledgements}

\bibliographystyle{aa}
\bibliography{ARES_II}

\appendix

\section{Five-parameter astrometric fit with best sample}\label{appendix:fitbest}

We run the five-parameter astrometric fit by using a subsample of our data. Specifically, we kept only \hst{} F160W and \jwst{} F444W measurements with \qfit $< 1$, together with the \spitzer{} data. The result is reported in Table~\ref{tab:5p_best}. All astrometric parameters are in agreement well within 1$\sigma$. However, the parameter uncertainties are larger and the reduced $\chi^2$ increased to $\sim$2, indicating that the formal positional errors in this subset might be slightly underestimated.

\begin{table}[h]
\centering
\caption{Astrometric parameters for W0855--07 with a five-parameter solution using only the best measurements in our sample.}\label{tab:5p_best}
\begin{tabular}{lr}
\hline
Parameter & Value \\
\hline
$\alpha_{\rm 2019.0}$ [deg]                  & $133.775679$ $\left(_{-3.6}^{+3.6}\,{\rm mas}\right)$ \\
$\delta_{\rm 2019.0}$ [deg]                  & $-7.243496$  $\left(_{-3.8}^{+3.9}\,{\rm mas}\right)$ \\
$\mu_\alpha \cos\delta$ [mas yr$^{-1}$]      & $-8125.51$   $\left(_{-0.86}^{+0.86}\right)$          \\
$\mu_\delta$  [mas yr$^{-1}$]                & $672.70$     $\left(_{-0.90}^{+0.88}\right)$          \\
$\varpi$ [mas]                               & $439.8$     $\left(_{-1.6}^{+1.6}\right)$             \\
$\Delta_{\alpha^*}^{\mathit{Spitzer}}$ [mas] & $13.0$       $\left(_{-5.9}^{+5.9}\right)$            \\
$\Delta_{\delta}^{\mathit{Spitzer}}$ [mas]   & $-1.3$       $\left(_{-6.3}^{+6.3}\right)$            \\
$\chi^2_{\rm r}$ & 2.04 \\
\hline
\end{tabular}
\end{table}

\section{MCMC corner plots}\label{appendix:corner}

\begin{figure*}[b]
    \centering
    \includegraphics[width=\columnwidth]{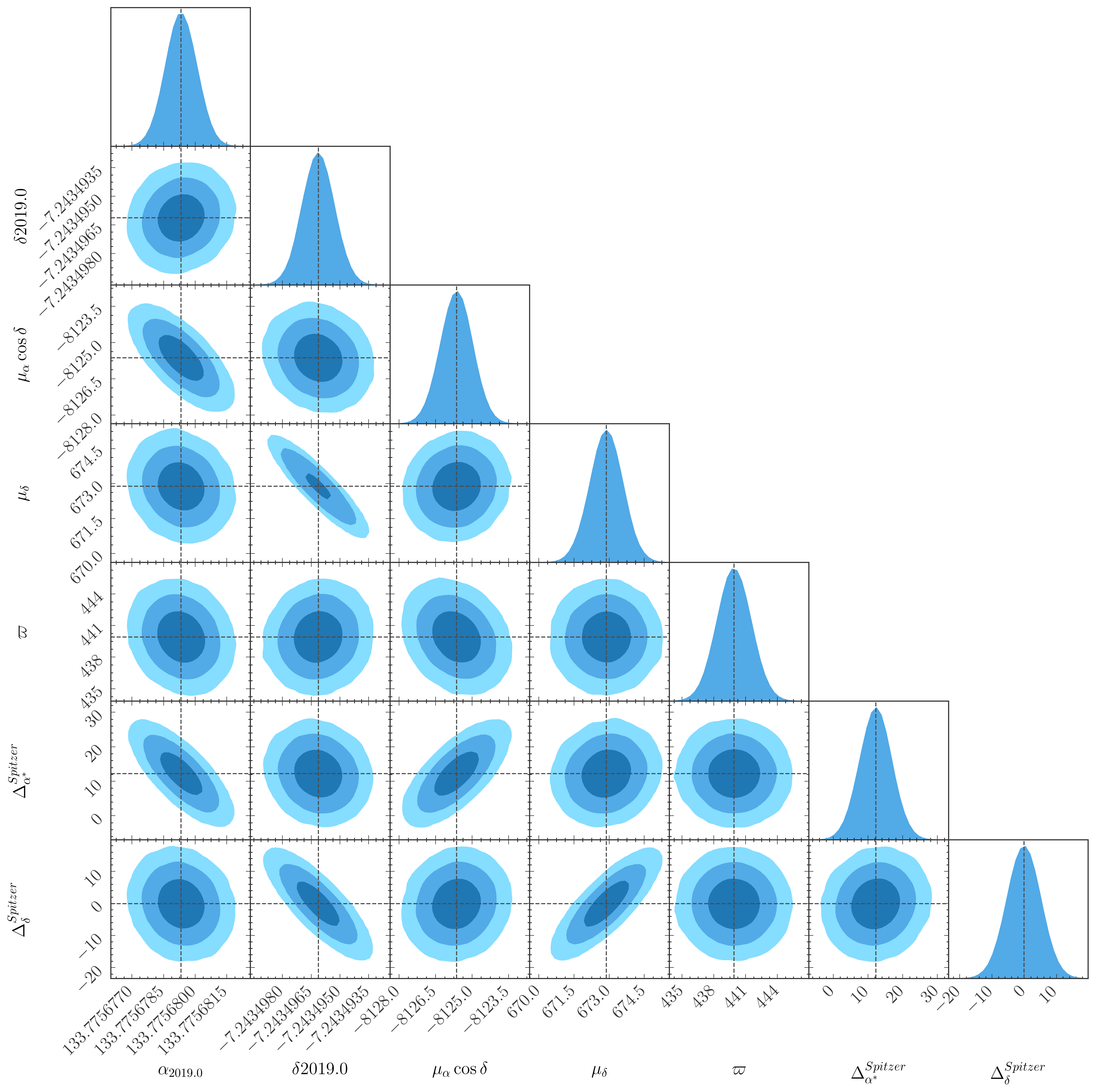}
    \includegraphics[width=\columnwidth]{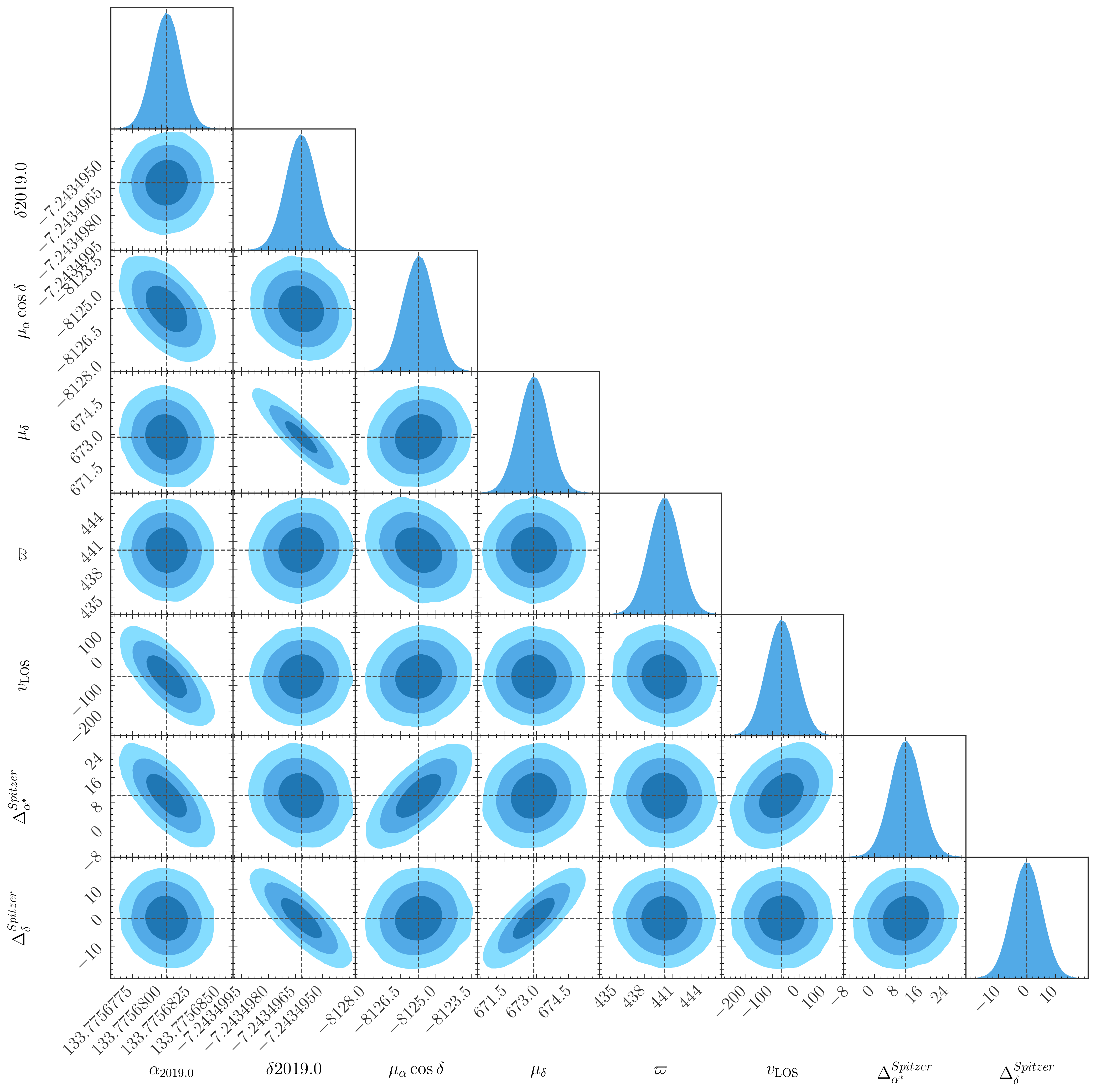}
    \caption{One- (histograms) and two-dimensional (marginalized) projections of the posterior-probability distributions of the five (left panels; Sect.~\ref{sec:astrometry5p}) and six (right panels; Sect.~\ref{sec:astrometry6p}) astrometric parameters of W0855--07. The dashed gray lines indicate the best-fit parameters. The marginalized posterior-probability distributions show 1, 2 and 3 $\sigma$ contour in different shades of blue.}
    \label{fig:corner}
\end{figure*}

This Appendix includes the corner plots (Fig.~\ref{fig:corner}) for the astrometric fits described in Sects.~\ref{sec:astrometry5p} and \ref{sec:astrometry6p} with the entire sample.\looseness=-4

\FloatBarrier
\onecolumn
\begin{landscape}
\section{Observed positions of W0855--07}\label{appendix:positions}

Table~\ref{tab:positions} provides the measurements of W0855--07 included in our fit, together with other useful quantities.

\begin{longtable}{cccccccccccc}
\caption{W0855--07's measurements used in our work.}\label{tab:positions}\\
\hline
Epoch & $x_{\rm c}$ & $\sigma_{x_{\rm c}}$ & $y_{\rm c}$ & $\sigma_{y_{\rm c}}$ & \qfit{} & Telescope/Filter & Image name & $\alpha$ & $\sigma_{\alpha}$ & $\delta$ & $\sigma_{\delta}$ \\
\hline
\endfirsthead
\caption{continued.}\\
\hline
\endhead
\hline
\endfoot
\multicolumn{12}{l}{\footnotesize $^a$ Image file-name prefix: \texttt{jw01230003001\_02101}} \\
\multicolumn{12}{l}{\footnotesize $^b$ Image file-name prefix: \texttt{jw01230003001\_02101}} \\
\endlastfoot
{[Julian Date]} & [pixel] & [pixel] & [pixel] & [pixel] & & & & [deg] & [mas] & [deg] & [mas] \\
2457469.9140241 & 567.923 & 0.646 & 566.025 & 0.956 & 1.881 & \hst{}/F105W & \texttt{ictz01itq} & 133.781914843 & 103.08 & $-$7.243954880 & 95.07 \\
2457469.9251933 & 573.799 & 0.646 & 567.824 & 0.956 & 1.640 & \hst{}/F105W & \texttt{ictz01iuq} & 133.781907810 & 103.08 & $-$7.244043701 & 95.07 \\
2457469.9789780 & 573.256 & 0.646 & 564.453 & 0.956 & 1.867 & \hst{}/F105W & \texttt{ictz01ixq} & 133.781925995 & 103.08 & $-$7.244026016 & 95.08 \\
2457469.9901471 & 578.053 & 0.646 & 567.584 & 0.956 & 2.494 & \hst{}/F105W & \texttt{ictz01izq} & 133.781906002 & 103.08 & $-$7.244058619 & 95.08 \\
2457475.7327982 & 565.621 & 1.160 & 560.474 & 0.286 & 1.966 & \hst{}/F105W & \texttt{ictz02c3q} & 133.781890264 & 100.25 & $-$7.244025353 & 104.96 \\
2457475.7439671 & 570.440 & 1.160 & 564.680 & 0.286 & 1.122 & \hst{}/F105W & \texttt{ictz02c8q} & 133.781843295 & 100.24 & $-$7.244031249 & 104.97 \\
2457475.7551364 & 574.275 & 1.160 & 568.198 & 0.286 & 7.281 & \hst{}/F105W & \texttt{ictz02c9q} & 133.781832629 & 100.25 & $-$7.244029125 & 104.96 \\
2457475.7977752 & 569.336 & 1.160 & 561.167 & 0.286 & 1.651 & \hst{}/F105W & \texttt{ictz02cjq} & 133.781877835 & 100.25 & $-$7.244004594 & 104.96 \\
2457471.1770798 & 569.191 & 0.646 & 565.434 & 0.956 & 1.744 & \hst{}/F105W & \texttt{ictz03soq} & 133.781886771 & 102.53 & $-$7.243996650 & 95.66 \\
2457471.2338622 & 573.709 & 0.646 & 568.245 & 0.956 & 1.489 & \hst{}/F105W & \texttt{ictz03spq} & 133.781883773 & 102.53 & $-$7.244028109 & 95.66 \\
2457471.2450311 & 571.489 & 0.646 & 562.258 & 0.956 & 1.940 & \hst{}/F105W & \texttt{ictz03srq} & 133.781834455 & 102.53 & $-$7.244049188 & 95.66 \\
2457471.3136656 & 577.177 & 0.646 & 568.048 & 0.956 & 1.816 & \hst{}/F105W & \texttt{ictz03suq} & 133.781895017 & 102.53 & $-$7.244021638 & 95.66 \\
2457449.1010150 & 566.766 & 2.569 & 561.017 & 1.947 & 2.078 & \hst{}/F105W & \texttt{icv601nqq} & 133.781816501 & 246.12 & $-$7.244149521 & 304.08 \\
2457449.1666111 & 565.888 & 2.569 & 562.042 & 1.947 & 4.302 & \hst{}/F105W & \texttt{icv601o7q} & 133.781894961 & 246.12 & $-$7.243990506 & 304.08 \\
2457449.1711250 & 565.341 & 2.569 & 566.066 & 1.947 & 2.086 & \hst{}/F105W & \texttt{icv601o9q} & 133.781834088 & 246.12 & $-$7.244011374 & 304.08 \\
2456987.2730286 & 558.756 & 0.099 & 556.239 & 0.459 & 1.876 & \hst{}/F110W & \texttt{icit01hvq} & 133.785115182 & 12.06 & $-$7.244308179 & 55.53 \\
2456987.2841975 & 562.536 & 0.099 & 558.640 & 0.459 & 9.990 & \hst{}/F110W & \texttt{icit01hwq} & 133.785116301 & 12.06 & $-$7.244277443 & 55.53 \\
2456987.2953666 & 566.497 & 0.099 & 563.063 & 0.459 & 2.004 & \hst{}/F110W & \texttt{icit01hxq} & 133.785122617 & 12.06 & $-$7.244313025 & 55.53 \\
2456987.3380981 & 562.871 & 0.099 & 556.235 & 0.459 & 1.389 & \hst{}/F110W & \texttt{icit01hzq} & 133.785120891 & 12.06 & $-$7.244308694 & 55.53 \\
2456987.3492671 & 566.575 & 0.099 & 559.350 & 0.459 & 1.153 & \hst{}/F110W & \texttt{icit01i0q} & 133.785119311 & 12.06 & $-$7.244302484 & 55.53 \\
2456987.3604360 & 570.177 & 0.099 & 563.513 & 0.459 & 4.159 & \hst{}/F110W & \texttt{icit01i2q} & 133.785113011 & 12.06 & $-$7.244329248 & 55.53 \\
2457085.2463763 & 564.359 & 0.168 & 561.027 & 0.124 & 1.956 & \hst{}/F110W & \texttt{icit02lzq} & 133.784339750 & 15.89 & $-$7.244234643 & 19.71 \\
2457085.2575456 & 568.350 & 0.168 & 564.213 & 0.124 & 0.943 & \hst{}/F110W & \texttt{icit02m0q} & 133.784340771 & 15.89 & $-$7.244244495 & 19.71 \\
2457085.3091659 & 572.101 & 0.168 & 567.828 & 0.124 & 0.966 & \hst{}/F110W & \texttt{icit02m1q} & 133.784329750 & 15.89 & $-$7.244240715 & 19.71 \\
2457085.3203348 & 568.264 & 0.168 & 561.381 & 0.124 & 0.974 & \hst{}/F110W & \texttt{icit02m3q} & 133.784325349 & 15.89 & $-$7.244232121 & 19.71 \\
2457085.3783441 & 572.118 & 0.168 & 564.206 & 0.124 & 1.650 & \hst{}/F110W & \texttt{icit02m4q} & 133.784338680 & 15.89 & $-$7.244241370 & 19.71 \\
2457085.3895130 & 575.827 & 0.168 & 567.690 & 0.124 & 1.351 & \hst{}/F110W & \texttt{icit02m6q} & 133.784332837 & 15.89 & $-$7.244238664 & 19.71 \\
2457123.5632058 & 568.927 & 0.215 & 559.362 & 0.219 & 1.796 & \hst{}/F110W & \texttt{icit04ccq} & 133.784044394 & 26.41 & $-$7.244188193 & 26.29 \\
2457123.6244673 & 572.563 & 0.215 & 562.798 & 0.219 & 1.024 & \hst{}/F110W & \texttt{icit04ceq} & 133.784044880 & 26.41 & $-$7.244182054 & 26.29 \\
2457123.6907750 & 576.548 & 0.215 & 565.885 & 0.219 & 1.328 & \hst{}/F110W & \texttt{icit04cfq} & 133.784043883 & 26.41 & $-$7.244192159 & 26.29 \\
2457123.7019441 & 572.484 & 0.215 & 559.178 & 0.219 & 1.255 & \hst{}/F110W & \texttt{icit04chq} & 133.784056481 & 26.41 & $-$7.244183330 & 26.29 \\
2457123.7570830 & 576.528 & 0.215 & 563.320 & 0.219 & 1.640 & \hst{}/F110W & \texttt{icit04ciq} & 133.784031317 & 26.41 & $-$7.244168540 & 26.29 \\
2457123.7682521 & 580.257 & 0.215 & 565.998 & 0.219 & 1.411 & \hst{}/F110W & \texttt{icit04cnq} & 133.784044923 & 26.41 & $-$7.244185093 & 26.29 \\
2457449.1798635 & 563.276 & 0.960 & 554.231 & 0.753 & 4.158 & \hst{}/F125W & \texttt{icv601odq} & 133.782070685 & 94.61 & $-$7.244118914 & 113.87 \\
2457449.1877339 & 564.434 & 0.960 & 558.946 & 0.752 & 1.352 & \hst{}/F125W & \texttt{icv601ohq} & 133.782065765 & 94.61 & $-$7.244058885 & 113.86 \\
2457449.1916691 & 559.728 & 0.960 & 556.912 & 0.752 & 2.235 & \hst{}/F125W & \texttt{icv601ojq} & 133.782086475 & 94.61 & $-$7.244058345 & 113.86 \\
2457449.2296321 & 561.562 & 0.960 & 555.609 & 0.752 & 1.115 & \hst{}/F125W & \texttt{icv602olq} & 133.782047425 & 94.67 & $-$7.244050301 & 113.82 \\
2457449.2335267 & 561.394 & 0.960 & 554.669 & 0.752 & 2.217 & \hst{}/F125W & \texttt{icv602onq} & 133.782079167 & 94.67 & $-$7.244055653 & 113.82 \\
2457449.2378958 & 565.477 & 0.960 & 558.183 & 0.752 & 1.866 & \hst{}/F125W & \texttt{icv602opq} & 133.782017659 & 94.67 & $-$7.244021330 & 113.82 \\
2457449.2417906 & 566.129 & 0.960 & 555.867 & 0.752 & 2.158 & \hst{}/F125W & \texttt{icv602orq} & 133.782084797 & 94.67 & $-$7.244067776 & 113.82 \\
2457449.2461598 & 563.773 & 0.960 & 560.672 & 0.752 & 9.990 & \hst{}/F125W & \texttt{icv602otq} & 133.782018517 & 94.67 & $-$7.244021113 & 113.82 \\
2457449.2500545 & 564.528 & 0.960 & 558.886 & 0.752 & 2.501 & \hst{}/F125W & \texttt{icv602ovq} & 133.782067533 & 94.67 & $-$7.244064444 & 113.82 \\
2457449.2544235 & 559.745 & 0.960 & 557.783 & 0.752 & 1.701 & \hst{}/F125W & \texttt{icv602oxq} & 133.782058863 & 94.67 & $-$7.244051037 & 113.82 \\
2457475.0829602 & 569.953 & 0.206 & 564.916 & 0.199 & 1.557 & \hst{}/F127M & \texttt{ictz04rsq} & 133.781866725 & 24.72 & $-$7.244019696 & 24.58 \\
2457475.0941293 & 573.211 & 0.206 & 568.189 & 0.199 & 0.994 & \hst{}/F127M & \texttt{ictz04rtq} & 133.781877274 & 24.72 & $-$7.244008971 & 24.58 \\
2457475.1373352 & 570.030 & 0.206 & 561.430 & 0.199 & 1.536 & \hst{}/F127M & \texttt{ictz04rvq} & 133.781874234 & 24.72 & $-$7.244020947 & 24.58 \\
2457475.1485041 & 573.257 & 0.206 & 564.949 & 0.199 & 1.189 & \hst{}/F127M & \texttt{ictz04rwq} & 133.781878446 & 24.72 & $-$7.244003450 & 24.58 \\
2457475.1596732 & 577.500 & 0.206 & 568.190 & 0.199 & 1.749 & \hst{}/F127M & \texttt{ictz04ryq} & 133.781868337 & 24.72 & $-$7.244018407 & 24.58 \\
2457475.8669764 & 565.778 & 0.206 & 561.364 & 0.199 & 1.624 & \hst{}/F127M & \texttt{ictz05cpq} & 133.781863910 & 24.72 & $-$7.244011943 & 24.58 \\
2457475.8781456 & 569.693 & 0.206 & 564.609 & 0.199 & 0.832 & \hst{}/F127M & \texttt{ictz05cqq} & 133.781860438 & 24.72 & $-$7.244018635 & 24.58 \\
2457475.8893145 & 573.049 & 0.206 & 567.946 & 0.199 & 1.319 & \hst{}/F127M & \texttt{ictz05crq} & 133.781867079 & 24.72 & $-$7.244008829 & 24.58 \\
2457475.9414556 & 573.502 & 0.206 & 564.380 & 0.199 & 1.733 & \hst{}/F127M & \texttt{ictz05cuq} & 133.781868481 & 24.72 & $-$7.244020134 & 24.58 \\
2457475.9526245 & 577.105 & 0.206 & 568.322 & 0.199 & 1.772 & \hst{}/F127M & \texttt{ictz05cwq} & 133.781854648 & 24.72 & $-$7.244002777 & 24.58 \\
2457484.8111663 & 566.427 & 0.133 & 560.882 & 0.222 & 1.582 & \hst{}/F127M & \texttt{ictz06o8q} & 133.781803851 & 21.67 & $-$7.244010565 & 22.72 \\
2457484.8223352 & 569.936 & 0.133 & 564.277 & 0.222 & 1.131 & \hst{}/F127M & \texttt{ictz06o9q} & 133.781806173 & 21.67 & $-$7.244004243 & 22.72 \\
2457484.8761430 & 573.531 & 0.133 & 568.121 & 0.222 & 1.788 & \hst{}/F127M & \texttt{ictz06oaq} & 133.781799254 & 21.67 & $-$7.243988053 & 22.72 \\
2457484.8873123 & 570.114 & 0.133 & 561.027 & 0.222 & 1.780 & \hst{}/F127M & \texttt{ictz06ocq} & 133.781803188 & 21.67 & $-$7.244002274 & 22.72 \\
2457484.8984812 & 574.158 & 0.133 & 564.419 & 0.222 & 1.460 & \hst{}/F127M & \texttt{ictz06odq} & 133.781793619 & 21.67 & $-$7.244008109 & 22.72 \\
2457484.9424049 & 577.717 & 0.133 & 567.950 & 0.222 & 2.247 & \hst{}/F127M & \texttt{ictz06ofq} & 133.781795836 & 21.67 & $-$7.243997099 & 22.72 \\
2457462.6791572 & 561.430 & 0.196 & 554.603 & 0.125 & 1.006 & \hst{}/F160W & \texttt{icv603irq} & 133.781964239 & 18.38 & $-$7.244041557 & 21.48 \\
2457462.6830521 & 561.374 & 0.196 & 554.542 & 0.125 & 1.179 & \hst{}/F160W & \texttt{icv603itq} & 133.781966625 & 18.38 & $-$7.244041335 & 21.48 \\
2457462.6874213 & 565.827 & 0.196 & 556.279 & 0.125 & 1.058 & \hst{}/F160W & \texttt{icv603ivq} & 133.781959544 & 18.38 & $-$7.244035751 & 21.48 \\
2457462.6913159 & 565.172 & 0.196 & 555.844 & 0.125 & 0.701 & \hst{}/F160W & \texttt{icv603ixq} & 133.781983464 & 18.38 & $-$7.244025624 & 21.48 \\
2457462.6956850 & 564.159 & 0.196 & 558.877 & 0.125 & 0.972 & \hst{}/F160W & \texttt{icv603izq} & 133.781956301 & 18.38 & $-$7.244035560 & 21.48 \\
2457462.6995798 & 563.921 & 0.196 & 558.600 & 0.125 & 0.656 & \hst{}/F160W & \texttt{icv603j1q} & 133.781968509 & 18.38 & $-$7.244034177 & 21.48 \\
2457462.7039491 & 559.403 & 0.196 & 556.929 & 0.125 & 0.889 & \hst{}/F160W & \texttt{icv603j3q} & 133.781974736 & 18.38 & $-$7.244036756 & 21.48 \\
2457462.7078437 & 559.457 & 0.196 & 557.230 & 0.125 & 0.612 & \hst{}/F160W & \texttt{icv603j5q} & 133.781965534 & 18.38 & $-$7.244033155 & 21.48 \\
2457462.7441228 & 561.374 & 0.196 & 554.718 & 0.125 & 0.952 & \hst{}/F160W & \texttt{icv603j7q} & 133.781963218 & 18.38 & $-$7.244038292 & 21.48 \\
2457462.7481621 & 561.302 & 0.196 & 554.711 & 0.125 & 0.495 & \hst{}/F160W & \texttt{icv603j9q} & 133.781964392 & 18.38 & $-$7.244036545 & 21.48 \\
2457462.7526758 & 565.846 & 0.196 & 555.953 & 0.125 & 0.618 & \hst{}/F160W & \texttt{icv603jbq} & 133.781969975 & 18.38 & $-$7.244042888 & 21.48 \\
2457462.7567152 & 565.761 & 0.196 & 556.185 & 0.125 & 1.092 & \hst{}/F160W & \texttt{icv603jdq} & 133.781964091 & 18.38 & $-$7.244036281 & 21.48 \\
2457462.7612291 & 563.975 & 0.196 & 558.764 & 0.125 & 0.787 & \hst{}/F160W & \texttt{icv603jfq} & 133.781964400 & 18.38 & $-$7.244033049 & 21.48 \\
2457462.7652684 & 564.162 & 0.196 & 558.958 & 0.125 & 5.346 & \hst{}/F160W & \texttt{icv603jhq} & 133.781955161 & 18.38 & $-$7.244034722 & 21.48 \\
2457462.7697824 & 559.598 & 0.196 & 557.027 & 0.125 & 1.122 & \hst{}/F160W & \texttt{icv603jjq} & 133.781969385 & 18.38 & $-$7.244040976 & 21.48 \\
2457462.7738217 & 559.443 & 0.196 & 556.900 & 0.125 & 1.133 & \hst{}/F160W & \texttt{icv603jlq} & 133.781976078 & 18.38 & $-$7.244039310 & 21.48 \\
2457462.8766109 & 561.205 & 0.196 & 554.859 & 0.125 & 0.583 & \hst{}/F160W & \texttt{icv603k3q} & 133.781963344 & 18.38 & $-$7.244031213 & 21.48 \\
2457462.8806506 & 561.369 & 0.196 & 554.855 & 0.125 & 1.021 & \hst{}/F160W & \texttt{icv603k5q} & 133.781959872 & 18.38 & $-$7.244035973 & 21.48 \\
2457462.8851643 & 565.737 & 0.196 & 556.203 & 0.125 & 1.026 & \hst{}/F160W & \texttt{icv603k7q} & 133.781965754 & 18.38 & $-$7.244035374 & 21.48 \\
2457462.8892035 & 565.763 & 0.196 & 556.470 & 0.125 & 0.544 & \hst{}/F160W & \texttt{icv603k9q} & 133.781956958 & 18.38 & $-$7.244031216 & 21.48 \\
2457462.8937176 & 564.005 & 0.196 & 558.938 & 0.125 & 0.799 & \hst{}/F160W & \texttt{icv603kbq} & 133.781959521 & 18.38 & $-$7.244030740 & 21.48 \\
2457462.8977569 & 564.022 & 0.196 & 558.740 & 0.125 & 1.198 & \hst{}/F160W & \texttt{icv603kdq} & 133.781964462 & 18.38 & $-$7.244034997 & 21.48 \\
2457462.9022709 & 559.427 & 0.196 & 557.500 & 0.125 & 1.094 & \hst{}/F160W & \texttt{icv603kfq} & 133.781959904 & 18.38 & $-$7.244027431 & 21.48 \\
2457462.9063102 & 559.455 & 0.196 & 556.971 & 0.125 & 1.190 & \hst{}/F160W & \texttt{icv603khq} & 133.781974482 & 18.38 & $-$7.244038215 & 21.48 \\
2457474.8681397 & 563.853 & 0.434 & 555.772 & 0.440 & 1.109 & \hst{}/F160W & \texttt{icv604qfq} & 133.781876223 & 53.29 & $-$7.244021206 & 52.81 \\
2457474.8764036 & 568.271 & 0.434 & 557.453 & 0.440 & 0.815 & \hst{}/F160W & \texttt{icv604qjq} & 133.781872928 & 53.29 & $-$7.244014770 & 52.81 \\
2457474.8802982 & 565.955 & 0.434 & 558.501 & 0.440 & 1.491 & \hst{}/F160W & \texttt{icv604qlq} & 133.781899661 & 53.29 & $-$7.243933851 & 52.81 \\
2457474.8846675 & 566.666 & 0.434 & 559.825 & 0.440 & 1.338 & \hst{}/F160W & \texttt{icv604qnq} & 133.781872910 & 53.29 & $-$7.244019219 & 52.81 \\
2457474.8885621 & 566.270 & 0.434 & 559.771 & 0.440 & 0.716 & \hst{}/F160W & \texttt{icv604qpq} & 133.781882591 & 53.29 & $-$7.244010834 & 52.81 \\
2457474.9371443 & 563.747 & 0.434 & 555.944 & 0.440 & 0.440 & \hst{}/F160W & \texttt{icv604qxq} & 133.781874273 & 53.29 & $-$7.244014718 & 52.81 \\
2457474.9416580 & 568.344 & 0.434 & 557.461 & 0.440 & 0.570 & \hst{}/F160W & \texttt{icv604qzq} & 133.781871013 & 53.29 & $-$7.244016647 & 52.81 \\
2457474.9456976 & 568.260 & 0.434 & 557.438 & 0.440 & 0.947 & \hst{}/F160W & \texttt{icv604r1q} & 133.781873119 & 53.29 & $-$7.244015014 & 52.81 \\
2457474.9502113 & 566.570 & 0.434 & 559.871 & 0.440 & 1.798 & \hst{}/F160W & \texttt{icv604r3q} & 133.781873923 & 53.29 & $-$7.244015765 & 52.81 \\
2457474.9587647 & 562.402 & 0.434 & 557.822 & 0.440 & 1.340 & \hst{}/F160W & \texttt{icv604r7q} & 133.781880133 & 53.29 & $-$7.244037109 & 52.81 \\
2457474.9628039 & 562.128 & 0.434 & 558.435 & 0.440 & 0.775 & \hst{}/F160W & \texttt{icv604r9q} & 133.781871193 & 53.29 & $-$7.244016668 & 52.81 \\
2457474.9993549 & 563.760 & 0.434 & 555.956 & 0.440 & 1.890 & \hst{}/F160W & \texttt{icv604rbq} & 133.781873445 & 53.29 & $-$7.244015031 & 52.81 \\
2457475.0033943 & 563.849 & 0.434 & 555.965 & 0.440 & 0.720 & \hst{}/F160W & \texttt{icv604rdq} & 133.781871153 & 53.29 & $-$7.244016967 & 52.81 \\
2457475.0079080 & 568.394 & 0.434 & 557.413 & 0.440 & 0.752 & \hst{}/F160W & \texttt{icv604rfq} & 133.781870912 & 53.29 & $-$7.244019140 & 52.81 \\
2457475.0119475 & 568.230 & 0.434 & 557.458 & 0.440 & 0.659 & \hst{}/F160W & \texttt{icv604rhq} & 133.781873246 & 53.29 & $-$7.244014278 & 52.81 \\
2457475.0164613 & 567.663 & 0.434 & 562.383 & 0.440 & 2.120 & \hst{}/F160W & \texttt{icv604rjq} & 133.781786287 & 53.29 & $-$7.243985805 & 52.81 \\
2457475.0205006 & 566.879 & 0.434 & 559.914 & 0.440 & 0.695 & \hst{}/F160W & \texttt{icv604rlq} & 133.781864921 & 53.29 & $-$7.244022822 & 52.81 \\
2457475.0250147 & 561.913 & 0.434 & 558.454 & 0.440 & 1.214 & \hst{}/F160W & \texttt{icv604rnq} & 133.781875672 & 53.29 & $-$7.244011063 & 52.81 \\
2457475.0290539 & 562.383 & 0.434 & 558.347 & 0.440 & 1.239 & \hst{}/F160W & \texttt{icv604rpq} & 133.781867487 & 53.29 & $-$7.244025582 & 52.81 \\
2457475.2177925 & 568.303 & 0.434 & 557.378 & 0.440 & 0.722 & \hst{}/F160W & \texttt{icv605s4q} & 133.781870754 & 53.28 & $-$7.244017272 & 52.81 \\
2457475.2216871 & 568.028 & 0.434 & 557.457 & 0.440 & 1.729 & \hst{}/F160W & \texttt{icv605s6q} & 133.781874638 & 53.28 & $-$7.244008943 & 52.81 \\
2457475.2260562 & 566.872 & 0.434 & 559.746 & 0.440 & 1.590 & \hst{}/F160W & \texttt{icv605s8q} & 133.781867690 & 53.28 & $-$7.244026537 & 52.81 \\
2457475.2299510 & 566.905 & 0.434 & 559.724 & 0.440 & 0.702 & \hst{}/F160W & \texttt{icv605saq} & 133.781867561 & 53.28 & $-$7.244028057 & 52.81 \\
2457475.2706051 & 562.302 & 0.434 & 558.447 & 0.440 & 0.550 & \hst{}/F160W & \texttt{icv605scq} & 133.781868041 & 53.28 & $-$7.244020059 & 52.81 \\
2457475.2744997 & 561.919 & 0.434 & 558.363 & 0.440 & 1.198 & \hst{}/F160W & \texttt{icv605seq} & 133.781878694 & 53.28 & $-$7.244012555 & 52.81 \\
2457475.2874221 & 568.244 & 0.434 & 557.567 & 0.440 & 0.492 & \hst{}/F160W & \texttt{icv605skq} & 133.781867099 & 53.28 & $-$7.244011729 & 52.81 \\
2457475.2914613 & 568.079 & 0.434 & 557.425 & 0.440 & 0.790 & \hst{}/F160W & \texttt{icv605smq} & 133.781874144 & 53.28 & $-$7.244011241 & 52.81 \\
2457475.3372717 & 566.640 & 0.434 & 559.861 & 0.440 & 0.664 & \hst{}/F160W & \texttt{icv605soq} & 133.781873554 & 53.28 & $-$7.244018085 & 52.81 \\
2457475.3413110 & 566.710 & 0.434 & 560.226 & 0.440 & 0.613 & \hst{}/F160W & \texttt{icv605sqq} & 133.781862704 & 53.28 & $-$7.244011393 & 52.81 \\
2457475.3458247 & 562.290 & 0.434 & 558.481 & 0.440 & 0.768 & \hst{}/F160W & \texttt{icv605ssq} & 133.781866723 & 53.28 & $-$7.244019187 & 52.81 \\
2457475.3968895 & 568.307 & 0.434 & 557.678 & 0.440 & 0.660 & \hst{}/F160W & \texttt{icv605t0q} & 133.781866377 & 53.28 & $-$7.244010908 & 52.81 \\
2457475.4009291 & 568.389 & 0.434 & 557.579 & 0.440 & 1.108 & \hst{}/F160W & \texttt{icv605t2q} & 133.781866647 & 53.28 & $-$7.244015118 & 52.81 \\
2457475.4094821 & 566.660 & 0.434 & 560.121 & 0.440 & 1.417 & \hst{}/F160W & \texttt{icv605t6q} & 133.781866498 & 53.28 & $-$7.244012698 & 52.81 \\
2457475.4139962 & 562.164 & 0.434 & 558.491 & 0.440 & 0.726 & \hst{}/F160W & \texttt{icv605t8q} & 133.781869174 & 53.28 & $-$7.244016103 & 52.81 \\
2457475.4180354 & 562.281 & 0.434 & 558.536 & 0.440 & 0.733 & \hst{}/F160W & \texttt{icv605taq} & 133.781864744 & 53.28 & $-$7.244018096 & 52.81 \\
2459891.2819877 & 428.692 & 0.115 & 721.092 & 0.080 & 0.556 & \hst{}/F160W & \texttt{iexm01i2q} & 133.767031163 & 13.42 & $-$7.242807969 & 10.57 \\
2459891.2880874 & 420.098 & 0.115 & 555.863 & 0.080 & 0.895 & \hst{}/F160W & \texttt{iexm01i4q} & 133.767043110 & 13.42 & $-$7.242803511 & 10.57 \\
2459891.2941870 & 410.897 & 0.115 & 390.745 & 0.080 & 1.143 & \hst{}/F160W & \texttt{iexm01i6q} & 133.767036203 & 13.42 & $-$7.242811819 & 10.57 \\
2459891.3004022 & 594.062 & 0.115 & 728.766 & 0.080 & 1.116 & \hst{}/F160W & \texttt{iexm01i8q} & 133.767032399 & 13.42 & $-$7.242811448 & 10.57 \\
2459891.3067911 & 585.088 & 0.115 & 563.373 & 0.080 & 0.476 & \hst{}/F160W & \texttt{iexm01iaq} & 133.767029774 & 13.42 & $-$7.242807883 & 10.57 \\
2459891.3482031 & 576.245 & 0.115 & 398.128 & 0.080 & 0.395 & \hst{}/F160W & \texttt{iexm01idq} & 133.767035036 & 13.42 & $-$7.242807323 & 10.57 \\
2459891.3544185 & 742.783 & 0.115 & 736.319 & 0.080 & 0.456 & \hst{}/F160W & \texttt{iexm01ifq} & 133.767029632 & 13.42 & $-$7.242811974 & 10.57 \\
2459891.3605296 & 750.409 & 0.115 & 562.812 & 0.080 & 0.628 & \hst{}/F160W & \texttt{iexm01ihq} & 133.767032711 & 13.42 & $-$7.242812484 & 10.57 \\
2459891.3666290 & 758.198 & 0.115 & 405.718 & 0.080 & 0.421 & \hst{}/F160W & \texttt{iexm01ijq} & 133.767036579 & 13.42 & $-$7.242808706 & 10.57 \\
2459891.3727748 & 576.866 & 0.115 & 571.806 & 0.080 & 0.472 & \hst{}/F160W & \texttt{iexm01ilq} & 133.767031102 & 13.42 & $-$7.242811037 & 10.57 \\
2460075.5356287 & 418.377 & 0.156 & 729.954 & 0.165 & 0.841 & \hst{}/F160W & \texttt{iexm02r3q} & 133.765655103 & 19.28 & $-$7.242641038 & 19.71 \\
2460075.5417283 & 409.415 & 0.156 & 564.705 & 0.165 & 0.374 & \hst{}/F160W & \texttt{iexm02r6q} & 133.765654950 & 19.28 & $-$7.242640866 & 19.71 \\
2460075.5478278 & 400.279 & 0.156 & 399.768 & 0.165 & 0.943 & \hst{}/F160W & \texttt{iexm02r8q} & 133.765654462 & 19.28 & $-$7.242628128 & 19.71 \\
2460075.5540431 & 583.779 & 0.156 & 737.565 & 0.165 & 0.773 & \hst{}/F160W & \texttt{iexm02raq} & 133.765650987 & 19.28 & $-$7.242640504 & 19.71 \\
2460075.5604320 & 574.942 & 0.156 & 571.982 & 0.165 & 1.152 & \hst{}/F160W & \texttt{iexm02rcq} & 133.765651349 & 19.28 & $-$7.242651625 & 19.71 \\
2460075.6017629 & 565.917 & 0.156 & 407.071 & 0.165 & 0.520 & \hst{}/F160W & \texttt{iexm02rfq} & 133.765650771 & 19.28 & $-$7.242640611 & 19.71 \\
2460075.6079783 & 732.659 & 0.156 & 745.284 & 0.165 & 0.917 & \hst{}/F160W & \texttt{iexm02rhq} & 133.765649162 & 19.28 & $-$7.242639360 & 19.71 \\
2460075.6140894 & 740.578 & 0.156 & 571.708 & 0.165 & 0.930 & \hst{}/F160W & \texttt{iexm02rjq} & 133.765637211 & 19.28 & $-$7.242643958 & 19.71 \\
2460075.6201889 & 747.829 & 0.156 & 414.514 & 0.165 & 0.540 & \hst{}/F160W & \texttt{iexm02rlq} & 133.765649385 & 19.28 & $-$7.242641882 & 19.71 \\
2460075.6263346 & 566.376 & 0.156 & 580.646 & 0.165 & 0.886 & \hst{}/F160W & \texttt{iexm02rnq} & 133.765657299 & 19.28 & $-$7.242636833 & 19.71 \\
2460622.0404284 & 986.159 & 0.040 & 941.899 & 0.112 & 1.088 & \hst{}/F160W & \texttt{if8s03trq} & 133.762478043 & 7.87 & $-$7.242429863 & 12.10 \\
2460622.0459491 & 977.215 & 0.040 & 776.827 & 0.112 & 0.982 & \hst{}/F160W & \texttt{if8s03ttq} & 133.762480736 & 7.87 & $-$7.242437404 & 12.10 \\
2459902.8477666 & 474.609 & 0.047 & 784.347 & 0.031 & 0.098 & \jwst{}/F444W & \texttt{\_00001}$^a$ & 133.766959978 & 2.12 & $-$7.242812305 & 2.83 \\
2459902.8524888 & 567.224 & 0.047 & 691.150 & 0.031 & 0.120 & \jwst{}/F444W & \texttt{\_00002}$^a$ & 133.766958331 & 2.12 & $-$7.242811224 & 2.83 \\
2460061.6401779 & 663.357 & 0.008 & 583.880 & 0.095 & 0.087 & \jwst{}/F444W & \texttt{\_00003}$^b$ & 133.765734609 & 5.90 & $-$7.242664110 & 1.39 \\
2460061.6447764 & 756.554 & 0.008 & 490.544 & 0.095 & 0.098 & \jwst{}/F444W & \texttt{\_00004}$^b$ & 133.765734333 & 5.90 & $-$7.242660780 & 1.39 \\
\hline
\hline
\end{longtable}
\tablefoot{Positions (corrected for geometric distortion) and corresponding errors are in WFC3/IR pixels for the \hst data, and in NIRCam long-wavelength-channel pixels of the \jwst data.}
\end{landscape}
\twocolumn

\end{document}